\documentclass{amsproc}

\usepackage{amssymb}
\usepackage{fullpage}
\usepackage[hidelinks]{hyperref}

\usepackage{bm} 
\usepackage{url}
\usepackage{comment}
\usepackage{thm-restate}
\makeatletter
\@ifundefined{newcounteralias}{}{%
  \let\orig@newcounteralias\newcounteralias
  \renewcommand*{\newcounteralias}[2]{%
    \def\@tempa{#1}\def\@tempb{#2}%
    \ifx\@tempa\@tempb\else\orig@newcounteralias{#1}{#2}\fi}}
\makeatother

\usepackage[colorinlistoftodos]{todonotes}

\usepackage{enumitem}
\usepackage{subcaption}
\usetikzlibrary{calc}

\usepackage{microtype}

\usepackage{relsize}

\newcommand{\body}{\textsf{body}}

\newcommand{\norm}[1]{\|#1\|}
\newcommand{\setof}[2]{\{{#1}\mid{#2}\}}        
\newcommand{\E}{\mathop{\mathbb E}}    
\newcommand{\dom}{\textsf{Dom}}

\newcommand{\degree}{\text{\sf deg}}

\newcommand{\fhtw}{\textsf{fhtw}}
\newcommand{\subw}{\textsf{subw}}

\newcommand{\issubw}{\textsf{is-subw}}
\newcommand{\fnfhtw}{\textsf{fn-fhtw}}
\newcommand{\fnsubw}{\textsf{fn-subw}}
\newcommand{\child}{\textsf{child}}

\newcommand{\inn}{\text{\sf in}}
\newcommand{\out}{\text{\sf out}}
\newcommand{\OUT}{\text{\sf OUT}}

\newcommand{\SC}{\text{\sf SC}}

\newcommand{\mon}{\text{\sf MON}}
\newcommand{\sub}{\text{\sf SUB}}

\newcommand{\faq}{\textsf{FAQ}}

\newcommand{\calH}{\mathcal H}

\newcommand{\calT}{\mathcal T}
\newcommand{\calA}{\mathcal A}
\newcommand{\calJ}{\mathcal J}
\newcommand{\cc}{\mathsf{cc}}

\theoremstyle{plain}                   
\newtheorem{thm}{Theorem}[section]
\newtheorem{lmm}[thm]{Lemma}
\newtheorem{prop}[thm]{Proposition}
\newtheorem{cor}[thm]{Corollary}
\newtheorem{defn}[thm]{Definition}

\theoremstyle{definition}              

\newtheorem{question}{Question}

\newtheorem{exnum}{Example}
\newtheorem{ex}[exnum]{Example}

\newcommand{\defeq}{\stackrel{\text{def}}{=}}

\newcommand{\R}{\mathbb R} 
\newcommand{\Rp}{\mathbb R_+} 

\newcommand{\cd}{\text{ :- }}

\newcommand{\true}{\text{\sf true}}
\newcommand{\false}{\text{\sf false}}
\newcommand{\pandaexpress}{\text{\sf PandaExpress}}

\newcommand{\tornado}{\text{\sf Tornado}}

\newcommand{\vars}{\text{\sf vars}}

\newcommand{\bigjoin}{\mathlarger{\mathlarger{\mathlarger{\Join}}}}
\newcommand{\td}{\text{\sf TD}}

\allowdisplaybreaks
\AtBeginDocument{%
  }

\title{Instance-Sensitive Query Evaluation Algorithms}

\author{Mahmoud Abo Khamis}
\author{Xiao Hu}
\author{Hung Q. Ngo}
\author{Dan Suciu}

\makeatletter

\newcommand{\authorinfo}[3]{%
  \begin{minipage}[t]{0.48\textwidth}
    \centering
    \textsc{#1}\\[3pt]
    {\small #2}\\
    {\small\ttfamily \href{mailto:#3}{#3}}
  \end{minipage}%
}

\def\@setauthors{%
  \vspace{1em}%
  \begin{center}
    \authorinfo
      {Mahmoud Abo Khamis}
      {University of Oxford}
      {mahmoud.abokhamis@cs.ox.ac.uk}
    \hfill
    \authorinfo
      {Xiao Hu}
      {University of Waterloo}
      {xiaohu@uwaterloo.ca}

    \par\vspace{1.5em}

    \authorinfo
      {Hung Q. Ngo}
      {Relational AI Inc.}
      {hung.q.ngo@gmail.com}
    \hfill
    \authorinfo
      {Dan Suciu}
      {University of Washington}
      {suciu@cs.washington.edu}
  \end{center}
  \vspace{1em}%
}

\let\@setaddresses\relax

\makeatother

\begin{document}
\begin{abstract}
Two pillars of the theory of conjunctive query evaluation are worst-case optimality and
instance optimality. The key theme of the worst-case optimal theory, leading up to the
$\mathsf{PANDA}$ framework, is to answer a query with the smallest possible intermediate
results in the worst case, subject to given degree constraints. While this theory is robust,
a worst-case guarantee may not reflect the best runtime for the instance at hand. Instance
optimality, represented by the Yannakakis algorithm, is a very strong guarantee, but it only
applies to free-connex acyclic queries. Output-sensitive algorithms attempt to bridge the
two worlds by taking into account one parameter of the instance, the output size. They go
beyond what the Yannakakis algorithm can guarantee, but remain limited to this single
parameter and to acyclic queries.

This paper takes a much further step towards instance-sensitive query evaluation. We develop
a theory and algorithms that retain the generality of $\mathsf{PANDA}$, yet adapt to far
more of the input instance than its output size. In addition to arbitrary degree
constraints, our framework exploits cardinality constraints that are \emph{not guarded} by
any input relation, namely the sizes of the projections of the join onto arbitrary sets of
variables, of which the output size is a special case. Our algorithm estimates these
cardinalities on the fly, so they need not be known in advance. The resulting complexity
measure, the {\em instance-sensitive submodular width}, thus depends only on the query, the
degree constraints, and the instance. It is never larger than the submodular width, and it
recovers the output-sensitive bounds for acyclic queries without knowing the output size.

Our approach is based on the following ideas. We introduce {\em monotonic-head queries},
which generalize conjunctive queries and disjunctive datalog rules by allowing the head to
be an arbitrary monotone Boolean formula over IDB atoms. We show that an unguarded
cardinality constraint implies a class of constraints on entropies, called {\em separator
constraints}, that a query plan can exploit. Our query plan, called the $\tornado$ query
plan, is a program of monotonic-head queries that subsumes the query plans of
$\mathsf{PANDA}$. Its cost is the instance-sensitive submodular width, and it can be
evaluated within this cost by using $\mathsf{PANDAExpress}$ as a black-box logical join
operator.
\end{abstract}

\maketitle
\section{Introduction}

\subsection{Motivation}

Two pillars of the theory of conjunctive query evaluation are instance optimality and
worst-case optimality. Instance optimality is a very strong guarantee. Its best-known
representative is the classic algorithm of Yannakakis~\cite{DBLP:conf/vldb/Yannakakis81},
which answers a free-connex acyclic query~\cite{DBLP:conf/csl/BaganDG07} in time $O(N +
\OUT)$, where $N$ is the input size and $\OUT$ is the output size. Unfortunately, this
guarantee only applies to free-connex acyclic queries.

The theory of worst-case optimality started with the AGM
bound~\cite{DBLP:conf/focs/AtseriasGM08} and the worst-case optimal join
algorithms~\cite{DBLP:conf/pods/NgoPRR12,DBLP:conf/icdt/Veldhuizen14}, and led up to the
$\mathsf{PANDA}$
framework~\cite{DBLP:conf/pods/Khamis0S17,theoretics:13722,DBLP:journals/pacmmod/KhamisNS26},
which generalizes Marx's notion of submodular width~\cite{DBLP:journals/jacm/Marx13} and is
grounded in information theory. The key theme of this theory is to answer a query with a
plan (in $\mathsf{PANDA}$, a union over different tree decompositions) whose intermediate
results are the smallest possible in the worst case, subject to \emph{degree constraints}
that model known statistics about the input relations.
This theory is robust. $\mathsf{PANDA}$ handles arbitrary input degree constraints, and it
has been extended to $\ell_p$-norm constraints~\cite{DBLP:journals/pacmmod/KhamisNOS24} and
to the fast matrix multiplication (FMM) operator~\cite{DBLP:journals/pacmmod/KhamisHS25}.
However, a worst-case guarantee may not reflect the best runtime for the instance at hand.

Output-sensitive algorithms attempt to bridge the two worlds by taking into account one
parameter of the instance, the output size. Starting from sparse matrix
multiplication~\cite{DBLP:conf/esa/PaghS14}, they now cover arbitrary acyclic
queries~\cite{DBLP:journals/pacmmod/Hu25,DBLP:journals/pacmmod/DeepZFK24}. They go beyond
what the Yannakakis algorithm can guarantee, but they remain limited in several ways. The
output size is the only parameter of the instance that they exploit, and the known
algorithms only work for acyclic queries with uniform input cardinality constraints.
Moreover, they are described using sophisticated combinatorial reasoning based on
heavy-light partitioning, which seems difficult to generalize from acyclic to arbitrary
conjunctive queries.

This brings us to the main question of this paper.

\begin{question}[Main Question]
How do we develop a theory and algorithms for query evaluation that are sensitive to the
input instance? The framework should not only be as general and robust as
$\mathsf{PANDA}$, but also capture many more parameters of the instance than the
output-sensitive algorithms do.
\label{q:main}
\end{question}

\subsection{Examples}\label{sec:examples}

To illustrate what $\mathsf{PANDA}$ and the output-sensitive algorithms can do, consider the
following three queries, where for simplicity we assume that every input relation has size
at most $N$:
\begin{align}
  Q_1() &\cd R(a,b) \wedge S(b,c) \wedge T(c,d) \wedge U(d,a) \label{eq:q:boolean:cycle}\\
  Q_2(a,b,c,d) &\cd R(a,b,x) \wedge S(b,x,y) \wedge T(x,y,c) \wedge U(y,c,d) \label{eq:q:path}\\
  Q_3(a,c) &\cd R(a,b) \wedge S(b,c) \wedge T(c,d) \wedge U(d,a) \label{eq:q:cycle:ac}
\end{align}
To answer $Q_1$, the query plan of
$\mathsf{PANDA}$~\cite{theoretics:13722,DBLP:journals/pacmmod/KhamisNS26} starts from the
following rule. Its head is a disjunction of two conjunctions, representing two tree
decompositions of the query:
\begin{align}
  \big(A_1(a,b,c) \wedge A_2(a,d,c)\big) \vee \big(B_1(b,a,d) \wedge B_2(b,c,d)\big)
  &\cd R(a,b) \wedge S(b,c) \wedge T(c,d) \wedge U(d,a) \label{eq:ddr:q1:dnf}
\end{align}
The semantics is that every satisfying tuple $(a,b,c,d)$ of the body must satisfy at least
one of the two tree decompositions. Relations $A_1, A_2, B_1, B_2$ satisfying these
semantics are called a \emph{model} of the rule. The \emph{size} of a model is $\max\{|A_1|,
|A_2|, |B_1|, |B_2|\}$, and the \emph{cost} of the query plan is the worst-case size of the
minimum model, subject to the constraint that all input relations have size at most $N$.
Once we have a model, we {\em calibrate} it: we semijoin-reduce $A_1$, $A_2$, $B_1$, and
$B_2$ against the input relations. After calibration, the answer to $Q_1$ can be obtained by
answering the two rules
\begin{align}
  Q_1^{(a)}() &\cd A_1(a,b,c) \wedge A_2(a,d,c) &&
  Q_1^{(b)}() \cd B_1(b,a,d) \wedge B_2(b,c,d)
  \label{eq:q1:td}
\end{align}
in time linear in the model size using Yannakakis's algorithm~\cite{DBLP:conf/vldb/Yannakakis81}.
Finally, the answer to $Q_1$ is $Q_1^{(a)} \vee Q_1^{(b)}$.
To compute a small model of the rule~\eqref{eq:ddr:q1:dnf},
$\mathsf{PANDA}$ rewrites it into the
logically equivalent rule
\begin{align}
  \begin{aligned}
    &\big(A_1(a,b,c) \vee B_1(b,a,d)\big) \wedge \big(A_1(a,b,c) \vee B_2(b,c,d)\big) \\
    &\wedge{} \big(A_2(a,d,c) \vee B_1(b,a,d)\big) \wedge \big(A_2(a,d,c) \vee B_2(b,c,d)\big)
  \end{aligned}
  &\cd R(a,b) \wedge S(b,c) \wedge T(c,d) \wedge U(d,a) \label{eq:ddr:q1:cnf}
\end{align}
The head is now in conjunctive normal form (CNF), a view that we build on in
Section~\ref{sec:positive-head}. Equivalently, we can think of rule~\eqref{eq:ddr:q1:cnf} as
four separate rules, called \emph{disjunctive datalog rules} (DDRs):
\begin{align}
  A_1(a,b,c) \vee B_1(b,a,d) &\cd R(a,b) \wedge S(b,c) \wedge T(c,d) \wedge U(d,a)
    \label{eq:ddr:q1:1}\\
  A_1(a,b,c) \vee B_2(b,c,d) &\cd R(a,b) \wedge S(b,c) \wedge T(c,d) \wedge U(d,a)
    \label{eq:ddr:q1:2}\\
  A_2(a,d,c) \vee B_1(b,a,d) &\cd R(a,b) \wedge S(b,c) \wedge T(c,d) \wedge U(d,a)
    \label{eq:ddr:q1:3}\\
  A_2(a,d,c) \vee B_2(b,c,d) &\cd R(a,b) \wedge S(b,c) \wedge T(c,d) \wedge U(d,a)
    \label{eq:ddr:q1:4}
\end{align}
Utilizing information theory, the $\mathsf{PANDAExpress}$
algorithm~\cite{DBLP:journals/pacmmod/KhamisNS26} can answer each of these rules in time
$\tilde O(N^{3/2})$. Stitching together the answers to the four rules, we obtain a model of
rule~\eqref{eq:ddr:q1:dnf}.

Now consider the query $Q_2$. Suppose that we are given an upper bound $\OUT = O(|Q_2|)$ on
the output size. Then, using a heavy-light partitioning algorithm,
Hu~\cite{DBLP:journals/pacmmod/Hu25} showed that $Q_2$ can be answered in time $\tilde O(N
\cdot \OUT^{1/2})$. Heavy-light partitioning is also a component at the heart of
$\mathsf{PANDA}$ and $\mathsf{PANDAExpress}$. However, before this paper, it was not known
how to unify these two independent lines of work. Ideally, Hu's heavy-light
argument~\cite{DBLP:journals/pacmmod/Hu25} should follow automatically from the
information-theoretic approach of $\mathsf{PANDA}$, where the query plan is constructed from
a proof sequence of Shannon inequalities.

To explain how this paper marries and generalizes the ideas of these two lines of work,
consider the query $Q_3$, which has the same body as $Q_1$. As before, suppose that we are
given an upper bound $\OUT = O(|Q_3|)$ on the output size. Deep et
al.~\cite{DBLP:journals/pacmmod/DeepZFK24} suggested using $\mathsf{PANDA}$ to compute the
two tree decompositions in rule~\eqref{eq:ddr:q1:dnf}, as if the query were $Q_1$. Because
each tree decomposition is acyclic, we can then apply Hu's
result~\cite{DBLP:journals/pacmmod/Hu25} to answer the query in time
$\tilde O(N^{3/2} \cdot \OUT^{1/2} + \OUT)$.

The query plan we introduce in this paper, called $\tornado$, answers $Q_3$ differently.
First, it computes the two tree decompositions represented by the relations $A_1, A_2, B_1,
B_2$, using $\mathsf{PANDAExpress}$ to compute the
rules~\eqref{eq:ddr:q1:1}--\eqref{eq:ddr:q1:4}, followed by calibration.
Note that the tree decomposition $A_1 \wedge A_2$ is
$\{a,c\}$-free-connex, so we can answer the query
\begin{align}
  Q_3^{(a)}(a,c) &\cd A_1(a,b,c) \wedge A_2(a,d,c)
\end{align}
in time linear in $\max\{|A_1|, |A_2|\}$ and the output size, where the former is $\tilde
O(N^{3/2})$ by the $\mathsf{PANDA}$ framework. This query computes part of the output. The second part of the output is still
witnessed by the other tree decomposition, encoded by $B_1 \wedge B_2$. The query plan now
dictates that we compute a model of the following rule:
\begin{align}
  A_1'(a,b,c) \wedge A_2'(a,d,c) &\cd R(a,b) \wedge S(b,c) \wedge T(c,d) \wedge U(d,a) \wedge
  B_1(b,a,d) \wedge B_2(b,c,d)
\end{align}
In particular, the head has exactly the same shape as the tree decomposition $A_1 \wedge
A_2$, which is $\{a,c\}$-free-connex. The body has all the input constraints, plus new
constraints guaranteed by the new relations $B_1$ and $B_2$. We call these new constraints
\emph{separator constraints}, because the nodes $b,d$ separate the outputs $a,c$ in the
query graph.
They allow us to construct an input to the $\mathsf{PANDAExpress}$
algorithm so that it computes a model of this rule in time $\tilde O(N^{4/3} \cdot
\OUT^{1/3})$.
After calibrating $A_1'$ and $A_2'$, the second part of the output is computed by the query
$Q_3^{(a')}$:
\begin{align}
  Q_3^{(a')}(a,c) &\cd A'_1(a,b,c) \wedge A'_2(a,d,c)
\end{align}
The final runtime of $\tilde O(N^{3/2} + N^{4/3} \cdot \OUT^{1/3} + \OUT)$ is strictly
better than that from Deep et al.~\cite{DBLP:journals/pacmmod/DeepZFK24}.

$\tornado$ query plans support parameters far beyond $\OUT$. For example, suppose that we
also have an upper bound $M_{bd}$ on the number of pairs $(b,d)$ that occur in the join of
the four input relations. Then, the relations $B_1$ and $B_2$ guarantee one more constraint
in the body of the rule above, and the runtime of $Q_3$ becomes
$
  \tilde O\left(N^{3/2} + \min\left\{N^{4/3} \cdot \OUT^{1/3}, \;
  N^{2/3} \cdot \OUT^{2/3} \cdot M_{bd}^{1/3}\right\} + \OUT\right).
$
The new term is smaller than the one that uses $\OUT$ alone whenever $\OUT \cdot M_{bd} <
N^2$. For instance, when $\OUT = N$ and $M_{bd} = N^{1/2}$, the runtime is $\tilde O(N^{3/2})$ instead
of $\tilde O(N^{5/3})$.

\subsection{Our contributions}

This paper answers Question~\ref{q:main} with the following contributions.

First, we generalize both the $\mathsf{PANDA}$ setting and the output-sensitivity setting.
In addition to the input degree constraints, we are given \emph{marginal constraints}, each
of which is an upper bound $M_{\bm Y}$ on the size of the projection of the join of the
input relations onto a set $\bm Y$ of variables. The output size is the special case where
$\bm Y$ is the set of free variables. We allow arbitrary sets $\bm Y$, and any number of
them.

Second, we show how to exploit the marginal constraints. Unlike a degree constraint, a
marginal constraint is not guarded by any input relation, and thus $\mathsf{PANDAExpress}$
cannot use it directly. We show, via the cross-entropy inequality, that it implies a new
class of constraints on entropies, called \emph{separator constraints}, which can be guarded
by the bag relations of a tree decomposition.

Third, we introduce \emph{monotonic-head rules}, which generalize both conjunctive queries
and disjunctive datalog rules, and the $\tornado$ query plans built from them. These plans
exploit separator constraints and subsume the query plans of $\mathsf{PANDA}$. Their cost is
a new complexity measure, the \emph{instance-sensitive submodular width}, and we show that
$\mathsf{PANDAExpress}$~\cite{DBLP:journals/pacmmod/KhamisNS26} can be used as a black box
to attain the runtime that it predicts, for any conjunctive query.

Fourth, we show that the framework is truly instance-sensitive, in that the values $M_{\bm
Y}$ do not have to be given. The $\tornado$ plan computes them on the fly, from the
intermediate relations it has already materialized. Hence, all marginal constraints can be
used at once, with their exact values, and the width has no parameters other than the query,
the input degree constraints, and the instance itself. It is never larger than the
submodular width, and it recovers the output-sensitive
bounds~\cite{DBLP:journals/pacmmod/Hu25} without the output size being given.

\subsection{Paper Organization}

The rest of the paper is organized as follows. Section~\ref{sec:prelims} reviews the necessary background
on disjunctive datalog rules, polymatroids and Shannon inequalities, degree
constraints, $\mathsf{PANDAExpress}$, and tree decompositions.
Section~\ref{sec:separator} defines marginal constraints and the separator
constraints they induce. Section~\ref{sec:positive-head} introduces monotonic-head rules,
which generalize both conjunctive queries and disjunctive datalog rules.
Section~\ref{sec:tornado} presents the $\tornado$ query plans, the instance-sensitive
submodular width, and the algorithm that attains it. Section~\ref{sec:implications} shows
how the framework recovers known results and gives new bounds for other queries, such as the
$4$-cycle query. Section~\ref{app:examples} analyzes further examples, including the
hexagon query. Related work is discussed in Section~\ref{sec:related}, and we conclude in
Section~\ref{sec:conclusions}.

\section{Background}
\label{sec:prelims}

\subsection{Conjunctive queries and disjunctive datalog rules}

Let $\bm V$ be a set of variables. An {\em atom} is an expression of
the form $R(\bm X)$, where $R$ is a relation symbol, and
$\bm X \subseteq \bm V$ is a set of variables.  A {\em schema}
$\Sigma$ is a set of atoms.  We assume w.l.o.g. that distinct atoms
have distinct sets of variables: if $R_1(\bm X), R_2(\bm Y)\in \Sigma$
are distinct atoms, then $\bm X\neq \bm Y$.

Given a finite domain $\dom$ and variables $\bm X \subseteq \bm V$, let $\dom^{\bm X}$
denote the set of all tuples over the variables in $\bm X$ with values from $\dom$. Given a
tuple $\bm t \in \dom^{\bm V}$, we use $\bm t_{\bm X}$ to denote the projection of $\bm t$
onto the variables in $\bm X$. A {\em database instance} $D$ over schema $\Sigma$ is a
mapping $\Sigma^D$ that assigns each atom $R(\bm X) \in \Sigma$ to a finite relation $R^{D} \subseteq
\dom^{\bm X}$. Usually the database instance is clear from the context, so we simply write
$R$ instead of $R^D$.

Given a database instance $\Sigma^D$ over schema $\Sigma$, the {\em
  full natural join} of the instance is the set of tuples
$\bm t \in \dom^{\bm V}$ that satisfy all atoms in $\Sigma$:
\begin{align}
  \bigjoin \Sigma^D & \defeq \setof{\bm t \in \dom^{\bm V}}{
    \bm t_{\bm X} \in R^D,
    \text{ for all } R(\bm X) \in \Sigma
  }
  \label{eq:full:join}
\end{align}

\begin{defn}[DDR and CQ]
Given two schemas $\Sigma_{\inn}$ and $\Sigma_{\out}$, a {\em disjunctive datalog rule} (DDR)
is the expression
\begin{align}
    \bigvee_{Q(\bm Z) \in \Sigma_{\out}} Q(\bm Z)
        &\cd  \bigwedge_{R(\bm X)\in \Sigma_{\inn}} R(\bm X)
    \label{eq:ddr}
\end{align}

The rule is called a {\em conjunctive query} if $\Sigma_{\out}$
contains only one atom.  Given an input database instance
$\Sigma_{\inn}^D$, a {\em model} (or {\em feasible output}) of the
DDR~\eqref{eq:ddr} is an output database instance $\Sigma_{\out}^D$
such that for every tuple $\bm t \in \bigjoin \Sigma_{\inn}^D$, there
exists at least one atom $Q(\bm Z) \in \Sigma_{\out}^D$ such that
$\bm t_{\bm Z} \in Q^D(\bm Z)$.
\label{defn:ddr}
\end{defn}

Without loss of generality, we assume that if $Q(\bm Z_1), Q(\bm Z_2) \in \Sigma_{\out}$
then $\bm Z_1 \neq \bm Z_2$. We will also write $\bm Z \in \Sigma_{\out}$ to mean
that $Q(\bm Z) \in \Sigma_{\out}$ for some relation symbol $Q$.
A model of a DDR is {\em minimal} if no proper subset of it is also a model.
The minimal model of a CQ is unique, but a DDR may have multiple minimal models.

\subsection{Polymatroids and Shannon Inequalities}

Let $\bm V$ be a set of variables. Let $\bm X, \bm Y \subseteq \bm V$ be disjoint sets of
variables, then the pair $\delta = (\bm Y | \bm X)$ is called a {\em monotonicity term}. A
monotonicity term of the form $\delta = (\bm Y | \emptyset)$ is called an {\em unconditional
monotonicity term}, in which case we simply write $\delta = \bm Y$. Let $\bm X, \bm Y, \bm Z
\subseteq \bm V$ be $3$ disjoint sets of variables, then the triple $\sigma = (\bm Y ; \bm Z
| \bm X)$ is called a {\em submodularity term}. Let $\mon$ and $\sub$ denote the sets of all
monotonicity terms and submodularity terms over $\bm V$, respectively.

For any two sets $\bm X, \bm Y$ of variables, we write $\bm X\bm Y$ for $\bm X \cup \bm Y$.
Given a function $h : 2^{\bm V} \to \R_+$, define
\begin{align}
    h(\delta) &\defeq h(\bm X \bm Y) - h(\bm X), && \delta = (\bm Y | \bm X) \\
    h(\sigma) &\defeq h(\bm X \bm Y) + h(\bm X  \bm Z) - h(\bm X  \bm Y  \bm Z) - h(\bm X)
    = h(\bm Y | \bm X) - h(\bm Y | \bm X \bm Z),
        && \sigma = (\bm Y ; \bm Z | \bm X)
\end{align}
The function $h$ can also be viewed interchangeably as a vector $\bm h = (h(\bm S))_{\bm S
\subseteq \bm V} \in \R_+^{2^{\bm V}}$. A function $h : 2^{\bm V} \to \R_+$ is called a {\em
polymatroid} if it satisfies all the {\em elemental Shannon inequalities}:
\begin{align}
    h(\emptyset) &= 0
    && h(\delta) \geq 0, \;\forall \delta \in \mon
    && h(\sigma) \geq 0, \;\forall \sigma \in \sub,
    \label{eqn:basic:shannon}
\end{align}
where $h(\delta) \geq 0$ is called the {\em monotonicity}
and $h(\sigma) \geq 0$ the {\em submodularity} property.

{\em Shannon inequalities} (beyond the elemental ones) are all inequalities obtained by
taking non-negative linear combinations of the elemental Shannon
inequalities~\eqref{eqn:basic:shannon}.
In other words, Shannon inequalities are linear inequalities that hold for all polymatroids.

\subsection{Degree constraints and output size bounds for DDRs}

\label{subsec:ddr}

Consider a database instance $\Sigma^D$ over schema $\Sigma$, $R^D$ be
one of its relations, and $\delta = (\bm Y|\bm X)$ be a monotonicity
term.  Let $\bm x \in \dom^{\bm X}$ be a data tuple.
Let\footnote{$S \ltimes T$ denotes the {\em semi-join reduce} operator
  defined by $S \ltimes T \defeq \pi_{\vars(S)}(S \Join T)$.}
$R^D_{|\bm X \cup \bm Y} \defeq \dom^{\bm X \cup \bm Y} \ltimes R^D$,
denote the {\em restriction} of $R^D$ onto $\bm X \cup \bm Y$; this
restriction is needed to define the degree notions below even in the
case when $\bm X \cup \bm Y \not\subseteq \vars(R)$.  Note that
$R^D_{|\bm X \cup \bm Y} = \pi_{\bm X \cup Y}(R^D)$ when
$\bm X \cup \bm Y \subseteq \vars(R)$.
The {\em degree} of $\bm x$ in $R^D$ with respect to $\bm Y$ is
\begin{align}
  \degree_{R^D}(\bm Y | \bm X = \bm x) &\defeq |\setof{\bm y \in \dom^{\bm Y}}{ (\bm x, \bm y) \in R^D_{|\bm X \cup \bm Y} }|. \label{eq:degree:x}
\end{align}
Let $N_\delta$ be a positive integer. If there is a relation $R \in \Sigma$ for which
$\degree_{R^D}(\bm Y | \bm X = \bm x) \leq N_\delta$ for every $\bm x \in \dom^{\bm X}$,
then we say that the instance $\Sigma^D$ satisfies the {\em degree constraint}
$(\delta, N_\delta)$.  More generally, let $\Delta\subseteq\mon$ be a
set of monotonicity terms and $\bm N = (N_\delta)_{\delta \in \Delta}$
be a vector of positive integers, one for each monotonicity term in
$\Delta$.  Then, $(\Delta, \bm N)$ is called a set of degree
constraints, and we say that the instance $\Sigma^D$ {\em satisfies}
$(\Delta, \bm N)$ if it satisfies every constraint in it, denoted by
$\Sigma^D \models (\Delta, \bm N)$.

The following upper bound from~\cite{theoretics:13722,DBLP:conf/pods/Khamis0S17}
is a generalization of the AGM bound~\cite{DBLP:conf/focs/AtseriasGM08}:

\begin{thm}[\cite{theoretics:13722,DBLP:conf/pods/Khamis0S17}]
\label{th:upper:bound}
Consider a DDR of the form~\eqref{eq:ddr} with input schema
$\Sigma_{\inn}$, and output schema $\Sigma_{\out}$.  Assume that there
exist two {\em non-negative} rational weight vectors
$\bm w \defeq (w_\delta)_{\delta \in \Delta}$ and
$\bm \lambda \defeq (\lambda_{\bm Z})_{\bm Z \in\Sigma_{\out}}$ with
$\norm{\bm \lambda}_1=1$, for which the following is a Shannon
inequality:
\begin{align}
    \sum_{\bm Z \in \Sigma_{\out}}\lambda_{\bm Z}\cdot h(\bm Z)
    & \leq \sum_{\delta \in \Delta} w_\delta \cdot h(\delta).
    \label{eqn:ddr:shearer}
\end{align}
Then, for any input instance $\Sigma^D_{\inn}$ that satisfies
$\Sigma^D_{\inn} \models (\Delta, \bm N)$, there exists a model
$\Sigma^D_{\out}$ for the DDR for which: {
  \begin{align}
    \max_{\bm Z \in \Sigma_{\out}} |Q^D(\bm Z)| &\leq \prod_{\delta \in \Delta} N_\delta^{w_\delta}  \label{eqn:ddr:output:size}
  \end{align}
  }
\end{thm}

If an input instance $\Sigma^D_{\inn}$ satisfies the degree constraints $(\Delta,\bm N)$,
then, for any probability measure $q$ on $\bigjoin(\Sigma^D_{\inn})$, its entropic vector
$h_q$ satisfies $h_q(\delta) \leq \log N_\delta$ for every $\delta \in \Delta$.  The proof of
Theorem~\ref{th:upper:bound} in~\cite{theoretics:13722} consists of
constructing a feasible solution $(Q^D)_{Q(\bm Z) \in \Sigma_{\out}}$
and a probability measure $q$ that is uniform on every $Q^D(\bm Z)$.

\subsection{Sub-probability measures}
\label{subsec:sub:prob:measures}

We review some very basic facts from finite and discrete measure
theory~\cite{measure-theory-tao}. All our measures are finite and discrete in this paper.
Let $\Omega$ be a finite set. A function $p : 2^\Omega \to R_+$ is called a {\em measure}
on $\Omega$ if $p(\emptyset)=0$ and $p(A) = \sum_{x \in A} p(x)$
for any $A \subseteq \Omega$.
In particular, to define a measure on $\Omega$, it is sufficient to define the values
of $p(x)$ for all $x \in \Omega$.
It is called a {\em sub-probability measure} if $p(\Omega) \leq 1$,
and a {\em probability measure} if $p(\Omega) = 1$.

Let $p$ be a measure on $\Omega$. If $\Omega = \Omega_1 \times \Omega_2$ is a Cartesian
product of two domains, then the measure $p_1(x_1) \defeq \sum_{x_2 \in \Omega_2} p(x_1, x_2),
\forall x_1 \in \Omega_1$ is called the {\em marginal measure} of $p$ on $\Omega_1$. Let $A
\subseteq \Omega$ with positive measure $p(A) > 0$, then the measure $p_{|A}(B) \defeq \frac{p(B
\cap A)}{p(A)}$ for any $B \subseteq \Omega$ is called the {\em conditional measure} of $p$ on
$A$. Typically we write $p(B|A)$ instead of $p_{|A}(B)$.

In this paper, we will deal with domains $\Omega = \dom^{\bm X}$ where $\bm X$ is some
set of variables, and $\dom$ is a finite set. A sub-probability measure $p$ on $\dom^{\bm X}$
will be denoted by $p_{\bm X}$. The aforementioned facts are specialized as follows.
Given a sub-probability measure $p_{\bm X \bm Y}$, the following marginal measure is a
sub-probability measure:
\begin{align}
    p_{\bm X}(\bm x) \defeq \sum_{\bm y \in \dom^{\bm Y}} p_{\bm X \bm Y}(\bm x, \bm y)
\label{eqn:marginal}
\end{align}
Given $\bm x \in \dom^{\bm X}$,
the following conditional measure is a sub-probability measure:
\begin{align}
    p_{\bm Y | \bm X = \bm x}(\bm y) &\defeq
        \begin{cases}
            \frac{p_{\bm X \bm Y}(\bm x, \bm y)}{p_{\bm X}(\bm x)} & \text{if } p_{\bm X}(\bm x) > 0 \\
            0 & \text{otherwise}
        \end{cases}
\label{eqn:conditional}
\end{align}
We follow a common convention in the literature and call a
\emph{conditional sub-probability measure} a function that associates,
to each value $\bm x \in \dom^{\bm X}$, a sub-probability measure
$p_{\bm Y | \bm X = \bm x}: \dom^{\bm Y} \rightarrow \Rp$.  Thus, we
may not have a distribution $p_{\bm X\bm Y}$ as
in~\eqref{eqn:conditional}, but instead we simply define a separate
sub-probability measure for each $\bm x$.  We also abbreviate
$p_{\bm Y | \bm X}(\bm y | \bm x)$ for of
$p_{\bm Y | \bm X = \bm x}(\bm y)$.

Given a monotonicity term $\delta = (\bm Y | \bm X)$, a tuple
$\bm t \in \dom^{\bm V}$ where $\bm X, \bm Y \subseteq \bm V$, and a
conditional sub-probability measure $p_{\bm Y | \bm X}$, define the
following shorthand notation:
\begin{align}
    p_{\delta}(\bm t) \defeq p_{\bm Y | \bm X}(\bm t_{\bm Y} | \bm t_{\bm X})
\end{align}
In particular, if $\delta = (\bm Z)$ was an unconditional monotonicity term,
then $p_{\bm Z}(\bm t) \defeq p_{\bm Z}(\bm t_{\bm Z})$.

\subsection{The $\pandaexpress$ algorithm}
\label{subsec:panda:express}

The $\pandaexpress$ algorithm~\cite{DBLP:journals/pacmmod/KhamisNS26} takes as input one
sub-probability measure $p_\delta$ for each $\delta \in \Delta$. It does not need the values
of these measures to be stored explicitly. Instead, it only needs to access each input
measure through the following API. Let $\delta = (\bm Y | \bm X)$. A {\em threshold
query} to $p_\delta$ takes as input a pair $(\bm x, \theta)$, where $\bm x \in \dom^{\bm
X}$ is a tuple and $\theta > 0$ is a threshold. It returns as output the list of all tuples
$\bm y \in \dom^{\bm Y}$ for which $p_\delta(\bm y | \bm x) \geq \theta$, each annotated
with its measure value $p_\delta(\bm y | \bm x)$.
Since $p_{\bm Y | \bm X = \bm x}$ is a
sub-probability measure, the answer contains at most $1/\theta$ tuples.

We say that $p_\delta$ is {\em threshold-enumerable} if it is stored
in a data structure called the \emph{guard of $\delta$}
that answers every threshold query in time $O((1 + k) \log N)$, where $k$ is the number of
tuples in the answer and $N$ is the input size. In particular, when $\bm X = \emptyset$, a
threshold query lists all the tuples $\bm y$ for which $p_\delta(\bm y) \geq \theta$. For
example, if the non-zero values of $p_\delta$ are stored in a table, then $p_\delta$ is
threshold-enumerable once we sort the tuples $\bm y$ of each $\bm x$ in decreasing order of
their measure values, because the answer to a threshold query is then a prefix of the sorted
list.

The following result can be distilled from the $\pandaexpress$
algorithm~\cite{DBLP:journals/pacmmod/KhamisNS26}.\footnote{The only difference
from~\cite{DBLP:journals/pacmmod/KhamisNS26} is the following. An unconditional input measure
$p_{\bm Y}$ may have more than $B$ tuples in its support. The algorithm keeps only the
tuples $\bm y$ for which $p_{\bm Y}(\bm y) \geq 1/B$, which it obtains with one threshold
query, and handles the remaining tuples in the same way as the heavy branch of a composition
step.}

\begin{thm}[The $\textsf{PandaExpress}$ Algorithm]
\label{th:panda}
  Consider a DDR~\eqref{eq:ddr} and input instance $\Sigma^D_\inn$, and let $\Delta$ be a set
of monotonicity terms. Let $\bm w = (w_\delta)_{\delta \in \Delta}$ and $\bm \lambda
= (\lambda_{\bm Z})_{\bm Z \in\Sigma_{\out}}$ with $\norm{\bm \lambda}_1=1$ be two
non-negative rational weight vectors for which~\eqref{eqn:ddr:shearer} is a Shannon
inequality. Suppose that, for each $\delta \in \Delta$, we are given a threshold-enumerable
sub-probability measure $p_\delta$, and that $B$ is a positive integer for which
\begin{align}
    \prod_{\delta \in \Delta} p_{\delta}(\bm t)^{w_\delta} &\geq \frac 1 B, && \forall \bm t \in \bigjoin \Sigma_\inn^D.
\label{eqn:probabilistic:inequality}
\end{align}
Then, the $\pandaexpress$ algorithm computes a model $\Sigma_{\out}^D$
of the DDR in which every relation has size at most $B$, in time
$O(B \log N)$, where $N$ is the input size.
\label{thm:panda:express}
\end{thm}

For example, suppose that every degree constraint $(\delta, N_\delta)$, where $\delta = (\bm
Y | \bm X)$, is witnessed by an input relation $R$ with $\bm X \cup \bm Y \subseteq
\vars(R)$. We assign to $\delta$ the uniform measure
\begin{align}
    p_\delta(\bm y | \bm x) &:= \frac{1}{N_\delta}
    \text{ if } (\bm x, \bm y) \in \pi_{\bm X \cup \bm Y} R^D, \text{ and } 0 \text{ otherwise.}
\label{eqn:uniform:measure}
\end{align}
It is a
sub-probability measure for every $\bm x$, because there are at most $N_\delta$ tuples $\bm
y$ for which $(\bm x, \bm y) \in \pi_{\bm X \cup \bm Y} R^D$. It is threshold-enumerable
once we sort $R^D$ in time $O(N \log N)$, because the answer to a threshold query $(\bm x,
\theta)$ consists of all the tuples $\bm y$ for which $(\bm x, \bm y) \in \pi_{\bm X \cup
\bm Y} R^D$ if $\theta \leq 1/N_\delta$, and is empty otherwise. Moreover, every tuple $\bm
t \in \bigjoin \Sigma_\inn^D$ satisfies $p_\delta(\bm t) = 1/N_\delta$. Hence,
inequality~\eqref{eqn:probabilistic:inequality} holds with $B := \lceil \prod_{\delta \in
\Delta} N_\delta^{w_\delta} \rceil$.
Theorem~\ref{thm:panda:express} then says that $\pandaexpress$ computes a model of the DDR
whose size matches the bound in Theorem~\ref{th:upper:bound}, in time $O(B \log N)$, for a
total runtime of $O((N+B) \log N)$.

\subsection{Tree decompositions}
\label{sec:td}

Consider a conjunctive query (CQ)
\begin{align}
    Q(\bm F) &\cd \bigwedge_{R(\bm X) \in \Sigma_\inn} R(\bm X)
    \label{eqn:cq}
\end{align}
where $\bm F \subseteq \bm V$ is the set of {\em free variables}.
A {\em tree decomposition} (TD) of $Q$ is a
pair $(T, \chi)$, where $T$ is a tree and $\chi : V(T) \to 2^{\bm V}$ maps every node $t$ of
$T$ to a set of variables $\chi(t)$, called a {\em bag}, such that: (i) for every atom
$R(\bm X) \in \Sigma_\inn$, there is a node $t$ for which $\bm X \subseteq \chi(t)$; and
(ii) for every variable $v \in \bm V$, the nodes $t$ for which $v \in \chi(t)$ form a
connected subtree of $T$. The query $Q$ is {\em acyclic} if it has a tree decomposition in
which every bag is the set of variables of an atom.

Let $\bm X \subseteq \bm V$ be a set of variables. A tree decomposition $(T, \chi)$ is {\em
$\bm X$-connex}~\cite{DBLP:conf/csl/BaganDG07} if there is a tree decomposition of $Q$ whose
bags are the bags of $T$ together with the bag $\bm X$.\footnote{Equivalently, $(T, \chi)$
is $\bm X$-connex if there is a connected subtree $T'$ of $T$ such that
$\bigcup_{s \in V(T')} \chi(s) = \bm X$.}
When $\bm X = \bm F$, we also say
that the tree decomposition is {\em $\bm F$-free-connex}, or simply {\em free-connex}. A
tree decomposition is {\em non-redundant} if no bag is a subset of another bag. Every
$\bm X$-connex tree decomposition can be turned into a non-redundant one that is still $\bm
X$-connex, by repeatedly merging a bag into a neighboring bag that contains it. We write $\td$ to
denote the set of all non-redundant tree decompositions of $Q$, and $\td[\bm X] \subseteq
\td$ to denote the set of those that are $\bm X$-connex. (These are finite sets, because two
tree decompositions with the same set of bags are considered the same.)

The {\em fractional edge cover number} of a set $\bm B \subseteq \bm V$, denoted by
$\rho^*_Q(\bm B)$, is the minimum total weight $\sum_{R(\bm X) \in \Sigma_\inn} w_R$ over
all weights $w_R \geq 0$ for which every variable $v \in \bm B$ satisfies $\sum_{R(\bm X)
\in \Sigma_\inn : v \in \bm X} w_R \geq 1$. The {\em free-connex fractional hypertree
width} of $Q$~\cite{DBLP:journals/pacmmod/Hu25} is
\begin{align}
  \fnfhtw(Q) &:= \min_{(T, \chi) \in \td[\bm F]} \max_{t \in V(T)} \rho^*_Q(\chi(t)).
  \label{eqn:fnfhtw}
\end{align}

For acyclic queries, we will also need to split $Q$ into subqueries that do not share any
non-free variable.

\begin{defn}[$\exists$-connected subqueries]
Let $Q$ be an acyclic CQ with free variables $\bm F$. Consider the graph whose vertices are
the atoms of $Q$, where two atoms are adjacent if they share a variable that is not in $\bm
F$. Let $m$ be the number of connected components of this graph. For $i \in [m]$, let $\bm
V_i$ be the set of variables of the atoms in the $i$-th connected component, and $\bm F_i :=
\bm F \cap \bm V_i$. The {\em $\exists$-connected subqueries} of $Q$ are the queries $Q_1,
\ldots, Q_m$, where $Q_i$ is the CQ with free variables $\bm F_i$ whose body is the
conjunction of the atoms in the $i$-th connected component.
\label{defn:exists:connected}
\end{defn}

\begin{defn}[Stitching]
Let $Q$ be an acyclic CQ with $\exists$-connected subqueries $Q_1, \ldots, Q_m$, and let
$(T_i, \chi_i)$ be a tree decomposition of $Q_i$, for every $i \in [m]$. A {\em stitching}
of $(T_i, \chi_i)_{i \in [m]}$ is a tree decomposition $(T, \chi)$ of $Q$ in which $T$ is
obtained from the disjoint union of the trees $T_1, \ldots, T_m$ by adding $m-1$ edges, and
$\chi(t) = \chi_i(t)$ for every node $t$ of $T_i$.
\label{defn:stitching}
\end{defn}

In English, a stitching connects the given tree decompositions into one tree, without
changing any bag. The following lemma states that this is always possible, and that
stitching preserves the connex property; we provide a proof for completeness.

\begin{lmm}[Adapted from~\cite{DBLP:journals/pacmmod/Hu25}]
Let $Q$ be an acyclic CQ with free variables $\bm F$ and $\exists$-connected subqueries
$Q_1, \ldots, Q_m$. Let $\bm C \subseteq \bm V \setminus \bm F$, and $\bm C_i := \bm C \cap
\bm V_i$ for $i \in [m]$. Then, the following hold:
\begin{itemize}
  \item[(i)] Every $Q_i$ is acyclic.
  \item[(ii)] Let $(T_i, \chi_i)$ be a tree decomposition of $Q_i$, for every $i \in [m]$.
  Then, a stitching of $(T_i, \chi_i)_{i \in [m]}$ exists. Moreover, if $(T_i, \chi_i)$ is
  $(\bm F_i \cup \bm C_i)$-connex for every $i \in [m]$, then every such stitching is an
  $(\bm F \cup \bm C)$-connex tree decomposition of $Q$.
  \item[(iii)] For every $(\bm F \cup \bm C)$-connex tree decomposition $(T, \chi)$ of $Q$,
  there is a stitching of $(\bm F_i \cup \bm C_i)$-connex tree decompositions of $Q_i$, $i
  \in [m]$, in which every bag is a subset of some bag of $T$.
  \item[(iv)] $\fnfhtw(Q) = \max_{i \in [m]} \fnfhtw(Q_i)$.
  \item[(v)] If $m = 1$ and $\bm F \neq \emptyset$, then $\fnfhtw(Q)$ is the minimum number of
  atoms of $Q$ whose variables together contain $\bm F$.
\end{itemize}
\label{lmm:exists:connected}
\end{lmm}
\begin{proof}
Let $\calJ$ be a join tree of $Q$, and let $\calJ_i$ denote the set of atoms of $Q_i$, for $i \in
[m]$.

\paragraph*{Part (i)}
It is straightforward to verify that $\calJ_i$ induces a connected subtree of $\calJ$. This subtree
is a join tree of $Q_i$, and thus $Q_i$ is acyclic.

\paragraph*{Part (ii)}
The sets $\calJ_1, \ldots, \calJ_m$ partition the atoms of $Q$ into connected subtrees of $\calJ$, and
thus exactly $m-1$ edges of $\calJ$ connect two different subtrees. Suppose that $\calJ_i$ and $\calJ_j$
are connected by an edge between the atoms $R_{ij} \in \calJ_i$ and $R_{ji} \in \calJ_j$. Then, we
connect a node of $T_i$ whose bag contains $R_{ij}$ to a node of $T_j$ whose bag contains
$R_{ji}$. It is straightforward to verify that the result is a tree decomposition of $Q$,
and that it is $(\bm F \cup \bm C)$-connex when $(T_i, \chi_i)$ is $(\bm F_i \cup \bm
C_i)$-connex for every $i \in [m]$. Every stitching has the same set of bags, and thus, in
this case, every stitching is $(\bm F \cup \bm C)$-connex.

\paragraph*{Part (iii)}
Let $(T, \chi)$ be an $(\bm F \cup \bm C)$-connex tree decomposition of $Q$. By definition,
there is a tree decomposition $(T', \chi')$ of $Q$ whose bags are the bags of $T$ together
with the bag $\bm F \cup \bm C$. For $i \in [m]$, let $\chi_i(t) := \chi(t) \cap \bm V_i$
and $\chi'_i(t) := \chi'(t) \cap \bm V_i$. Both $(T, \chi_i)$ and $(T', \chi'_i)$ are tree
decompositions of $Q_i$: every atom $R(\bm X)$ of $Q_i$ satisfies $\bm X \subseteq \bm V_i$,
and thus it is still contained in a bag; and for every variable $v \in \bm V_i$, the nodes
whose bags contain $v$ do not change. The bags of $(T', \chi'_i)$ are the bags of $(T,
\chi_i)$ together with the bag $(\bm F \cup \bm C) \cap \bm V_i = \bm F_i \cup \bm C_i$.
Hence, $(T, \chi_i)$ is an $(\bm F_i \cup \bm C_i)$-connex tree decomposition of $Q_i$. By
part (ii), there is a stitching of $(T, \chi_i)_{i \in [m]}$. Every bag of this stitching
is of the form $\chi(t) \cap \bm V_i$, which is a subset of the bag $\chi(t)$ of $T$.

\paragraph*{Part (iv)}
This is Lemma~3.3 in~\cite{DBLP:journals/pacmmod/Hu25}.

\paragraph*{Part (v)}
By Lemma~3.4 in~\cite{DBLP:journals/pacmmod/Hu25}, if $m = 1$ then $\fnfhtw(Q) =
\rho^*_Q(\bm F)$. Since $Q$ is acyclic, we shall show that the fractional edge cover number
for $\bm F$ is the same as the integral edge cover number, which proves the desired claim.
Consider a fractional weight assignment $w_R$ for each atom $R(\bm X)$ of $Q$ that
covers $\bm F$. Consider the join tree $\calJ$, pick an arbitrary node as the root, and
repeatedly apply the following steps until the tree is empty. A free variable is {\em
uncovered} if it does not occur in any atom selected so far.
\begin{itemize}
\item Remove any leaf node that does not contain any uncovered free variable.
\item If there is a leaf node whose uncovered free variables are all contained in the parent
node, remove it as well, and give its weight to the parent node.
\item If there is a leaf node that contains an uncovered free variable {\em not} contained
in the parent node (if any), then its weight is at least $1$; select it and remove it.
\end{itemize}
In the end, the selected atoms form an integral edge cover of $\bm F$, and their number is
at most the total weight.

\end{proof}

\section{Marginal and Separator Constraints}\label{sec:separator}

Let us recall how the $\mathsf{PANDA}$ framework makes use of the degree constraints
$(\Delta, \bm N)$. It answers a CQ by answering a collection of DDRs of the
form~\eqref{eq:ddr}, each in time proportional to its worst-case output size subject to the
degree constraints. For example, it answers the query $Q_1$ from~\eqref{eq:q:boolean:cycle}
via the four DDRs~\eqref{eq:ddr:q1:1}--\eqref{eq:ddr:q1:4}, each in time $\tilde
O(N^{3/2})$. To bound the output size of a DDR, we take the entropy function $h$ of a
distribution over the tuples in $\bigjoin \Sigma_\inn^D$. Then, $h$ is a polymatroid that
satisfies $h(\delta) \leq \log N_\delta$ for every $\delta \in \Delta$, and these
constraints define a linear program whose optimal value upper-bounds the output size of the
DDR.

\subsection{Marginal Constraints}\label{sec:marginal:constraints}

The degree constraints are satisfied by individual input relations $R^D$.  We now introduce
a new class of constraints that capture much more closely the properties of the particular
database instance, including the correlations between the input relations.

\begin{defn}[Marginal constraints]
Let $\bm Y \subseteq \bm V$ be a set of variables, and $M$ be a positive integer. We say
that the database instance $\Sigma_\inn^D$ satisfies the {\em marginal constraint} $(\bm Y,
M)$ if
\begin{align}
  \left|\pi_{\bm Y}  \left(\bigjoin\Sigma_\inn^D\right)\right| &\leq M.
\label{eq:constraint:m}
\end{align}
More generally, let $\Psi \subseteq 2^{\bm V}$ be a collection of subsets of variables, and
$\bm M = (M_{\bm Y})_{\bm Y \in \Psi}$ be a vector of positive integers. Then, $(\Psi, \bm
M)$ is called a set of {\em marginal constraints}, and we say that the instance
$\Sigma_\inn^D$ {\em satisfies} $(\Psi, \bm M)$ if it satisfies $(\bm Y, M_{\bm Y})$ for
every $\bm Y \in \Psi$, denoted by $\Sigma_\inn^D \models (\Psi, \bm M)$.
\end{defn}

Theorem~\ref{th:upper:bound} immediately extends to marginal constraints $(\Psi, \bm M)$,
because the entropic vector $h_q$ used in its proof also satisfies $h(\bm Y) \leq \log
M_{\bm Y}$ for every $\bm Y \in \Psi$. However, the algorithm of Theorem~\ref{th:panda}
cannot use a marginal constraint $(\bm Y, M)$ in general, because the term $(\bm Y |
\emptyset)$ has no guard. Computing a guard may even be the very problem that we are trying
to solve. For instance, for the query $Q_2$ in Section~\ref{sec:examples} and $\bm Y =
\{a,b,c,d\}$, a guard is the output of the query.

\subsection{Separator Constraints}\label{sec:separator:constraints}

A marginal constraint $(\bm Y, M)$ can improve the bound in Theorem~\ref{th:upper:bound},
but in general it doesn't have a guard, hence it cannot be used in an algorithm.  We
describe here how to derive from the marginal constraint a set of more refined constraints
called {\em separator constraints}, which use entropic terms consisting of subsets of $\bm
Y$, for which we do have guards.  The $\tornado$ algorithm described later uses the
separator constraints to compute the DDR in time given by the improved bound of
Theorem~\ref{th:upper:bound}.

We view a schema $\Sigma_{\inn}$ as a hypergraph, and call the \emph{neighbors} of a
variable $x$ all variables $y$ that co-occur with $x$ in some atom.  If $\bm C$ and $\bm Y$
are sets of variables, then we denote by $\Sigma_{\inn}-\bm C$ the hypergraph obtained by
removing $\bm C$ from the vertex set and from every hyperedge, and by
$\cc(\Sigma_{\inn}-\bm C, \bm Y)$ the set of its connected components that contain at least one
variable of $\bm Y$, where each component is a set of variables.

\begin{defn}[Separator constraint]
  Fix an input schema $\Sigma_{\inn}$. A {\em separator constraint} is a triple $\gamma :=
  (\bm Y, M, \bm C)$, where $(\bm Y, M)$ is a marginal constraint and $\bm C \subseteq \bm
  V$ is a set of variables, called a {\em separator set}. We also write $M_\gamma$ for $M$.
  For each component $\bm K \in \cc(\Sigma_{\inn} - \bm C, \bm Y)$, let $\partial \bm K
  \subseteq \bm C$ denote the set of its neighbors in $\bm C$. A polymatroid $h \in \Gamma_n$ {\em
  satisfies} $\gamma$ if
\begin{align}
  h(\gamma) := h(\bm Y \cap \bm C) +
  \sum_{\bm K \in \cc(\Sigma_{\inn} - \bm C, \bm Y)}
  h(\bm Y \cap \bm K \mid \partial \bm K) &\leq \log M.
  \label{eqn:separator:constraint}
\end{align}
\end{defn}

\begin{ex}
Consider the query $Q_2$ from~\eqref{eq:q:path}, which has the marginal constraint $(abcd,
\OUT)$. The separator set $\bm C_1 = xy$ generates two components, $ab$ and $cd$, both of
which have the neighbors $xy$ in $\bm C_1$. The separator set $\bm C_2 = abxy$ generates a
single component, $cd$, whose neighbors in $\bm C_2$ are $xy$. Finally, the separator set
$\bm C_3 = abx$ generates the component $ycd$, whose neighbors in $\bm C_3$ are $bx$.
The separator constraints associated with these three separator sets are
\begin{align*}
  \gamma_1 &= (abcd, \OUT, xy): & h(ab \mid xy) + h(cd \mid xy) &\leq \log \OUT, \\
  \gamma_2 &= (abcd, \OUT, abxy): & h(ab) + h(cd \mid xy) &\leq \log \OUT, \\
  \gamma_3 &= (abcd, \OUT, abx): & h(ab) + h(cd \mid bx) &\leq \log \OUT.
\end{align*}
\label{ex:q2:sc}
\end{ex}

If $\bm C \supseteq \bm Y$, then $h(\gamma) = h(\bm Y)$,
and~\eqref{eqn:separator:constraint} simply states that $h$ satisfies the marginal
constraint $h(\bm Y) \leq \log M$. Thus, if $h$ satisfies all separator constraints derived
from $(\bm Y,M)$, then it also satisfies the marginal constraint. We prove a converse:

\begin{lmm}[Validity of separator constraints]
  Let $\Sigma_\inn^D$ be a database instance that satisfies the marginal constraint $(\bm Y,
  M)$. Then, for any separator constraint $\gamma = (\bm Y, M, \bm C)$ and any distribution
  $q$ over $\bigjoin(\Sigma^D_\inn)$, the entropy function $h_q$ satisfies $\gamma$, i.e.,
  it satisfies~\eqref{eqn:separator:constraint}.
\label{lmm:separator}
\end{lmm}
\begin{proof}
We use the following shorthand throughout the paper. Let $\cc(\Sigma_{\inn} - \bm C, \bm Y) =
\{\bm K_1, \ldots, \bm K_k\}$, and define
\begin{align}
  \bm Y_0 &:= \bm Y \cap \bm C, &
  \bm Y_i &:= \bm Y \cap \bm K_i, \quad \bm C_i := \partial \bm K_i, \quad i \in [k].
            \label{eqn:sep:shorthand}
\end{align}
Then, the separator constraint~\eqref{eqn:separator:constraint} reads $h(\bm Y_0) +
\sum_{i=1}^k h(\bm Y_i \mid \bm C_i) \leq \log M$. Let $J := \bigjoin(\Sigma^D_{\inn})$,
and define the following measures, where the degrees in $J$ are as in~\eqref{eq:degree:x}
and $\bm c_i := \pi_{\bm C_i}(\bm c)$:
\begin{align}
  p_i(\bm y_i \mid \bm c_i) &:=
  \frac{1}{\degree_J(\bm Y_i \mid \bm C_i = \bm c_i)},
  && (\bm y_i, \bm c_i) \in \pi_{\bm Y_i \cup \bm C_i} J, \; i \in [k],
  \label{eqn:sep:pi} \\
  p_0(\bm y_0) &:= \frac{1}{M} \cdot
  \max_{\substack{\bm c \in \pi_{\bm C} J \\ \pi_{\bm Y_0}(\bm c) = \bm y_0}} \;
  \prod_{i=1}^k \degree_J(\bm Y_i \mid \bm C_i = \bm c_i),
  && \bm y_0 \in \pi_{\bm Y_0} J.
  \label{eqn:sep:pk}
\end{align}
The join $J$ satisfies a join dependency on $\bm C$. In particular, the following hold for any
$\bm c \in \pi_{\bm C} J$:
\begin{align}
  \degree_J(\bm Y \mid \bm C = \bm c) &= \prod_{i=1}^k \degree_J(\bm Y_i \mid \bm C = \bm c),
  &
  \degree_J(\bm Y_i \mid \bm C = \bm c) &= \degree_J(\bm Y_i \mid \bm C_i = \bm c_i),
  \; i \in [k],
  \label{eq:mvd}
\end{align}
where $\bm c_i := \pi_{\bm C_i}(\bm c)$. In the first identity we used the fact that
$\degree_J(\bm Y_0 \mid \bm C = \bm c) = 1$.

For each $i \in [k]$, we have $\sum_{\bm y_i} p_i(\bm y_i \mid \bm c_i) = 1$ for every $\bm
c_i$, because exactly $\degree_J(\bm Y_i \mid \bm C_i = \bm c_i)$ tuples $\bm y_i$ occur
with $\bm c_i$. We claim that $p_0$ is a sub-probability measure. To see this, note that
for every $\bm y_0 \in \pi_{\bm Y_0} J$,
\begin{align*}
  p_0(\bm y_0)
  &= \frac{1}{M} \cdot
  \max_{\substack{\bm c \in \pi_{\bm C} J \\ \pi_{\bm Y_0}(\bm c) = \bm y_0}} \;
  \prod_{i=1}^k \degree_J(\bm Y_i \mid \bm C_i = \bm c_i) \\
  (\text{due to \eqref{eq:mvd}})
  &= \frac{1}{M} \cdot
  \max_{\substack{\bm c \in \pi_{\bm C} J \\ \pi_{\bm Y_0}(\bm c) = \bm y_0}} \;
  \degree_J(\bm Y \mid \bm C = \bm c) \\
(\text{because } \pi_{\bm Y_0}(\bm c) = \bm y_0)  &\leq \frac{1}{M} \cdot \degree_J(\bm Y \mid \bm Y_0 = \bm y_0).
\end{align*}
Hence,
\begin{align*}
  \sum_{\bm y_0 \in \pi_{\bm Y_0} J} p_0(\bm y_0)
  &\leq \frac{1}{M} \sum_{\bm y_0 \in \pi_{\bm Y_0} J}
     \degree_J(\bm Y \mid \bm Y_0 = \bm y_0)
  = \frac{|\pi_{\bm Y} J|}{M}
  \leq 1,
\end{align*}
where the last inequality is the marginal constraint $(\bm Y, M)$.

Now, let $q$ be an arbitrary distribution over $J$, and let $h := h_q$ be its entropy
function.
Below, $\bm y_0$, $\bm y_i$, and $\bm c_i$ denote the projections of a
random tuple drawn from $q$ onto $\bm Y_0$, $\bm Y_i$, and $\bm C_i$,
respectively. From the cross-entropy
inequality~\cite{cover-thomas},\footnote{Recall that, if $h$ is the
  entropy function of a distribution $q$, then
  $h(\bm X) = \E_q[-\log q(\bm x)]$ and
  $h(\bm Y \mid \bm C) = \E_q[-\log q(\bm y \mid \bm c)]$, where
  $q(\bm x)$ and $q(\bm y \mid \bm c)$ denote the marginal and
  conditional probabilities under $q$. The cross-entropy inequality,
  also known as Gibbs' inequality or the information
  inequality~\cite[Theorem 2.6.3]{cover-thomas}, states that for any
  two probability distributions $q$ and $p$ on the same finite set,
  $\E_q[-\log q(\bm x)] \leq \E_q[-\log p(\bm x)]$; equivalently, the
  relative entropy $D(q \| p)$ is non-negative. The conditional
  version,
  $\E_q[-\log q(\bm y \mid \bm c)] \leq \E_q[-\log p(\bm y \mid \bm
  c)]$, follows by applying the inequality to $q(\cdot \mid \bm c)$
  and $p(\cdot \mid \bm c)$ for each $\bm c$, and then averaging over
  $\bm c$.} we have
\begin{align*}
  h(\bm Y_i \mid \bm C_i) &= \E_q[-\log q(\bm y_i \mid \bm c_i)]
    \leq \E_q[-\log p_i(\bm y_i \mid \bm c_i)], && i \in [k],\\
  h(\bm Y_0) &= \E_q[-\log q(\bm y_0)] \leq \E_q[-\log p_0(\bm y_0)].
\end{align*}
Note that, while $p_0$ is not necessarily a probability measure but only a sub-probability
measure, the second inequality still holds. This follows from Jensen's inequality:
$\E_q\left[\log \frac{p_0(\bm y_0)}{q(\bm y_0)}\right] \leq \log \E_q\left[\frac{p_0(\bm
y_0)}{q(\bm y_0)}\right] \leq \log \sum_{\bm y_0} p_0(\bm y_0) \leq 0$.
Hence, adding up all these inequalities,
\begin{align}
  h(\bm Y_0) + \sum_{i=1}^k h(\bm Y_i \mid \bm C_i)
  &\leq \E_q\left[-\log p_0(\bm y_0) - \sum_{i=1}^k \log p_i(\bm y_i \mid \bm c_i)\right] \\
  &= \E_q\left[\log \frac{1}{p_0(\bm y_0) \cdot \prod_{i=1}^k p_i(\bm y_i \mid \bm c_i)}\right]
    \label{eq:sep:expectation} \\
  &\leq \log M.
\end{align}
The last inequality holds because the quantity inside the expectation is at most $\log
M$ for every tuple $\bm v \in J$ in the support of $q$. To see this, fix such a
tuple $\bm v$, and let $\bm c := \pi_{\bm C} \bm v$. Since $\bm c$ is one of the tuples
over which the maximum in~\eqref{eqn:sep:pk} is taken, we have
\begin{align*}
  p_0(\bm y_0) &\geq \frac{\prod_{i=1}^k \degree_J(\bm Y_i \mid \bm C_i = \bm c_i)}{M}
  \qquad\text{while}\qquad
  \prod_{i=1}^k p_i(\bm y_i \mid \bm c_i)
  = \frac{1}{\prod_{i=1}^k \degree_J(\bm Y_i \mid \bm C_i = \bm c_i)},
\end{align*}
which implies our claim.
\end{proof}

\subsection{Guarding the Separator Constraints}\label{sec:guarding}

The degree constraints are {\em guarded} by the input relations, in the following sense:
for every degree constraint $(\delta, N_\delta)$, we can compute in linear time a
sub-probability measure $p_\delta$ such that $p_\delta(\bm t) \geq 1/N_\delta$ for every
tuple $\bm t \in \bigjoin \Sigma_\inn$; see~\eqref{eqn:uniform:measure}. These
sub-probability measures are then fed into the $\mathsf{PANDAExpress}$ algorithm, as stated
in Theorem~\ref{thm:panda:express}.

In order to make use of the separator constraints, we needto be able to construct the
corresponding sub-probability measures efficiently, to feed them into the
$\mathsf{PANDAExpress}$ algorithm in the same manner as the degree constraints. As shall be
seen later, in a $\tornado$ query plan, the relations that we have at our disposal are the
bag relations of a tree decomposition computed earlier in the plan. In particular, a guard
for a separator constraint is now a set of relations,  not just a single one. We next define
when such a tree decomposition allows us to construct these measures.

\begin{defn}[Guarding a separator constraint]
Let $(T, \chi)$ be a tree decomposition of $Q$. The {\em hypergraph of $T$}, denoted by
$\calH_T$, is the hypergraph whose vertices are the variables $\bm V$ and whose hyperedges are
the bags of $T$. Let $\gamma = (\bm Y, M, \bm C)$ be a separator constraint, and let
$\gamma_T$ denote the constraint~\eqref{eqn:separator:constraint} in which the components
and their neighbors are defined with respect to $\calH_T$ instead of $\Sigma_{\inn}$, with
$h(\gamma_T)$ and $M_{\gamma_T}$ defined accordingly. We say that $(T, \chi)$ {\em guards}
$\gamma_T$ if the following conditions hold:
\begin{itemize}
  \item[(i)] $(T, \chi)$ is $(\bm Y \cup \bm C)$-connex;
  \item[(ii)] $(T, \chi)$ is $(\bm Y \cap \bm C)$-connex;
  \item[(iii)] for every component $\bm K \in \cc(\calH_T - \bm C, \bm Y)$, there is a bag
  of $T$ that contains $\partial \bm K$.
\end{itemize}
\label{defn:guard}
\end{defn}
Intuitively, in the shorthand~\eqref{eqn:sep:shorthand}, Condition (iii) ensures that the
degrees $\degree_J(\bm Y_i \mid \bm C_i = \bm c_i)$, which define the measures $p_i$ in the proof of
Lemma~\ref{lmm:separator}, can be computed in linear time, while Condition (ii) ensures
that the tuples $\bm y_0$ with large measure $p_0(\bm y_0)$ can be listed efficiently.
In Lemma~\ref{lmm:guard} below, we use this shorthand with respect to $\calH_T$, and $\bm y_i$
and $\bm c_i$ denote the projections of a tuple onto $\bm Y_i$ and $\bm C_i$.
\begin{lmm}
Let $(T, \chi)$ be a tree decomposition that guards $\gamma_T$, for some separator
constraint $\gamma = (\bm Y, M, \bm C)$, and let $Q_t$ be a relation over $\chi(t)$ for
every $t \in V(T)$. Let $N$ be the total size of these relations, and let $J :=
\bigjoin_{t \in V(T)} Q_t$ denote their join. Suppose that $|\pi_{\bm Y} J| \leq M$.
Then, in time $O(N \log N)$, we can
compute threshold-enumerable sub-probability measures $p_0$ and $p_i$, $i \in [k]$, such
that, for every tuple in $J$,
\begin{align}
  p_0(\bm y_0) \cdot \prod_{i=1}^k p_i(\bm y_i \mid \bm c_i) &\geq \frac{1}{M}.
  \label{eqn:guard:separator}
\end{align}
\label{lmm:guard}
\end{lmm}
\begin{proof}
Consider the acyclic query whose atoms are the bag atoms $Q_t(\chi(t))$, $t \in V(T)$; its
hypergraph is $\calH_T$ and its output is $J$. The proof of Lemma~\ref{lmm:separator}, applied
to this query, shows that the measures $p_i$ and $p_0$ defined in~\eqref{eqn:sep:pi}
and~\eqref{eqn:sep:pk} are sub-probability measures satisfying~\eqref{eqn:guard:separator}.
It remains to show that they are threshold-enumerable. We semijoin-reduce the relations, so
that $Q_t = \pi_{\chi(t)} J$ for every $t \in V(T)$.

Fix $i \in [k]$, and let $T_i := \{t \in V(T) \mid \chi(t) \cap \bm K_i \neq \emptyset\}$.
Since $\bm K_i$ is a connected component of $\calH_T - \bm C$, the nodes $T_i$ induce a subtree
of $T$ whose bags are subsets of $\bm K_i \cup \bm C_i$, and thus
\begin{align*}
  \pi_{\bm K_i \cup \bm C_i} J &= \bigjoin_{t \in T_i} Q_t.
\end{align*}
We claim that the query on the right-hand side is $(\bm Y_i \cup \bm C_i)$-connex. To see
this, recall from Condition (i) that there is a tree decomposition $T'$ whose bags are the
bags of $T$ together with the bag $\bm Y \cup \bm C$. Intersecting every bag of $T'$ with
$\bm K_i \cup \bm C_i$ gives another tree decomposition, in which the bags of $T_i$ are
unchanged, the bag $\bm Y \cup \bm C$ becomes $\bm Y_i \cup \bm C_i$, and every other bag
becomes a subset of $\bm C_i$. The latter bags are contained in the bag $\bm Y_i \cup \bm
C_i$, and thus can be removed. What remains is a tree decomposition whose bags are the bags
of $T_i$ together with the bag $\bm Y_i \cup \bm C_i$, which proves the claim.

From the claim, and the fact that $\bm C_i$ is contained in a bag (Condition (iii)), it
follows that in $O(N)$ time~\cite{DBLP:conf/pods/KhamisNR16} we can compute the factor
\begin{align*}
  d_i(\bm c_i) &:= \degree_J(\bm Y_i \mid \bm C_i = \bm c_i)
  = \Bigl|\pi_{\bm Y_i} \sigma_{\bm C_i = \bm c_i} \bigjoin_{t \in T_i} Q_t\Bigr|,
  && \bm c_i \in \pi_{\bm C_i} J,
\end{align*}
after which the tuples $\bm y_i$ that occur with a given $\bm c_i$ can be listed in time
proportional to their number. Since $p_i(\bm y_i \mid \bm c_i) = 1/d_i(\bm c_i)$, a
threshold query $(\bm c_i, \theta)$ returns all of these tuples if $d_i(\bm c_i) \leq
1/\theta$, and nothing otherwise.

For $p_0$, the definition~\eqref{eqn:sep:pk} reads
\begin{align*}
  M \cdot p_0(\bm y_0) &=
  \max_{\substack{\bm c \in \pi_{\bm C} J \\ \pi_{\bm Y_0} \bm c = \bm y_0}} \;
  \prod_{i=1}^k d_i(\bm c_i),
\end{align*}
which is an $\faq$ query~\cite{DBLP:conf/pods/KhamisNR16} over the $(\max, \times)$ semiring with free variables $\bm Y_0$,
whose factors are the relations $Q_t$ and the factors $d_i$. Every $d_i$ fits in a bag of
$T$ by Condition (iii), and $T$ is $\bm Y_0$-connex by Condition (ii). Hence, variable
elimination gives a factorized representation of $p_0$, as
a product of factors of size $O(N)$ over the variables $\bm Y_0$, from which a threshold query is answered by
enumerating the tuples $\bm y_0$ in decreasing order of $p_0(\bm y_0)$ with $O(\log N)$
delay~\cite{DBLP:journals/pvldb/TziavelisAGRY20,DBLP:conf/icdt/DeepK21}, stopping at the
threshold.
\end{proof}

\section{Monotonic-head Rules}\label{sec:positive-head}

In order to make effective use of the marginal constraints, we need a new type of query
plan, called $\tornado$. The building block of a $\tornado$ query plan is a rule that we
shall refer to as a {\em monotonic-head rule}. In this section, we define these rules and
develop complexity measures for them. In particular, a $\tornado$ query plan is a program of
monotonic-head rules, and the cost of each rule is measured by its worst-case output size
bound. This is in much the same way as a DDR has a worst-case output size bound
(Theorem~\ref{th:upper:bound}), and $\mathsf{PANDA}$ computes a model of the DDR in time
proportional to this bound.

\begin{defn}[Monotonic-head rule]
Let $\Sigma_\inn$ and $\Sigma_\out$ be two schemas, and let $f$ be a monotone Boolean
function over the atoms in $\Sigma_\out$; in particular, each variable of $f$ is an atom
$Q(\bm Z) \in \Sigma_\out$. Then, the rule
\begin{align}
  f\left((Q(\bm Z))_{Q(\bm Z) \in \Sigma_\out}\right)
    &\cd \bigwedge_{R(\bm X) \in \Sigma_\inn} R(\bm X)
  \label{eq:mhr}
\end{align}
is called a {\em monotonic-head rule}.
Given a database instance over the input schema $\Sigma_\inn$, a {\em model} of the
rule~\eqref{eq:mhr} is a database instance over the output schema $\Sigma_\out$ such that,
for every tuple $\bm t \in \bigjoin \Sigma_\inn$ satisfying the body, $f(\bm
t_{\Sigma_\out})$ is $\true$. Here, $f(\bm t_{\Sigma_\out})$ denotes the value of $f$ when
each variable $Q(\bm Z)$ is assigned $\true$ if $\bm t_{\bm Z} \in Q$, and $\false$
otherwise.
\label{defn:mhr}
\end{defn}

Note that the rules we have seen so far are all monotonic-head rules. A CQ, such as
$Q_1$, $Q_2$, or $Q_3$ in~\eqref{eq:q:boolean:cycle}--\eqref{eq:q:cycle:ac}, is the
special case where $f$ is a single variable. A DDR, such as any of the
rules~\eqref{eq:ddr:q1:1}--\eqref{eq:ddr:q1:4}, is the special case where $f$ is a
disjunction of variables. Finally, the head of rule~\eqref{eq:ddr:q1:dnf} is a monotone
function written in disjunctive normal form (DNF), while the head of
rule~\eqref{eq:ddr:q1:cnf} is the same function written in conjunctive normal form (CNF).

A very important point to note is that an arbitrary monotonic-head rule does not, in
general, have a unique minimal model, unless its head is a conjunction of atoms.
Nevertheless, thanks to
the generality of $\mathsf{PANDA}$, we can still derive a good upper bound on the size of a
small model using the $\mathsf{PANDA}$ approach, by rewriting the head of the rule into CNF.

We start with a basic fact about monotone Boolean functions. Throughout, we assume that $f$
is not a constant function. A {\em clause} is a disjunction of variables of $f$. Since each
variable of $f$ is an atom in $\Sigma_\out$, we identify a clause with the set of atoms
occurring in it, which is a schema $\Sigma' \subseteq \Sigma_\out$. It is well
known~\cite{DBLP:books/daglib/0028067} that every monotone Boolean function $f$ can be
written {\em uniquely} as a conjunction of clauses in which no clause is a subset of
another. We call this representation the {\em irredundant CNF} of $f$, and write it as
\begin{align}
  f &= \bigwedge_{j \in [m]} \; \bigvee_{Q(\bm Z) \in \Sigma_j} Q(\bm Z),
  \label{eq:irredundant:cnf}
\end{align}
where $\Sigma_1, \dots, \Sigma_m \subseteq \Sigma_\out$ are the clauses.

The irredundant CNF allows us to bound the size of a model of a monotonic-head rule, using
the output size bound for DDRs from the $\mathsf{PANDA}$ framework. The bound takes into
account the degree constraints and, in addition, any set of constraints of the
form~\eqref{eqn:separator:constraint}.

\begin{prop}
Consider a monotonic-head rule of the form~\eqref{eq:mhr}, where the irredundant CNF of
$f$ has clauses $\Sigma_1, \dots, \Sigma_m$, and where $\Sigma_\inn \models (\Delta, \bm
N)$. In addition, let $\SC$ be a (possibly empty) set of constraints of the
form~\eqref{eqn:separator:constraint}, each of which comes with sub-probability measures
satisfying~\eqref{eqn:guard:separator} for every tuple in $\bigjoin \Sigma_\inn$. For each
$j \in [m]$, define
\begin{align}
  B_j := \min_{\bm \lambda, \bm w} \quad
    & \prod_{\delta \in \Delta} N_\delta^{w_\delta} \cdot
      \prod_{\gamma \in \SC} M_\gamma^{w_\gamma}
  \label{eq:mhr:Bj} \\
  \text{s.t.} \quad
    & \sum_{\bm Z \in \Sigma_j} \lambda_{\bm Z} \cdot h(\bm Z) \leq
    \sum_{\delta \in \Delta} w_\delta \cdot h(\delta) +
    \sum_{\gamma \in \SC} w_\gamma \cdot h(\gamma)
    \text{ is a Shannon inequality,} \nonumber \\
    & \norm{\bm \lambda}_1 = 1, \quad \bm \lambda \geq \bm 0, \quad \bm w \geq \bm 0. \nonumber
\end{align}
Then, for any input instance $\Sigma_\inn$, there exists a model $\Sigma_\out$ of the rule
for which
\begin{align}
  \max_{Q(\bm Z) \in \Sigma_\out} |Q| &\leq m \cdot \max_{j \in [m]} \lceil B_j \rceil.
  \label{eq:mhr:bound}
\end{align}
Moreover, if the measures given with the constraints in $\SC$ are threshold-enumerable, then
such a model can be computed in time $O((N + \max_{j \in [m]} B_j) \log N)$ in data
complexity, where $N$ is the size of $\Sigma_\inn$.
\label{prop:mhr:bound}
\end{prop}
\begin{proof}
Replacing the head of the rule~\eqref{eq:mhr} by its irredundant
CNF~\eqref{eq:irredundant:cnf}, we obtain an equivalent rule whose head is a conjunction of
disjunctions. The conjunction in the head means that the rule is equivalent to a collection
of $m$ rules, one for each clause:
\begin{align}
  \bigvee_{Q(\bm Z) \in \Sigma_j} Q(\bm Z)
    &\cd \bigwedge_{R(\bm X) \in \Sigma_\inn} R(\bm X),
    && j \in [m].
  \label{eq:mhr:ddr}
\end{align}
In particular, a database instance over $\Sigma_\out$ is a model of the
rule~\eqref{eq:mhr} if and only if, for every $j \in [m]$, its restriction to $\Sigma_j$ is
a model of the $j$-th rule in~\eqref{eq:mhr:ddr}.

Each rule in~\eqref{eq:mhr:ddr} is a DDR with input schema $\Sigma_\inn$ and output schema
$\Sigma_j$. Fix $j \in [m]$, and let $(\bm \lambda, \bm w)$ be an optimal solution
to~\eqref{eq:mhr:Bj}. The right-hand side of the corresponding Shannon inequality is a
non-negative combination of monotonicity terms: the terms $\delta \in \Delta$ with weights
$w_\delta$, and the terms of each constraint $\gamma \in \SC$, all with the same weight
$w_\gamma$. To each $\delta \in \Delta$, we assign the uniform
measure~\eqref{eqn:uniform:measure}; to the terms of each $\gamma \in \SC$, we assign the
measures that come with $\gamma$. Then, for every tuple $\bm t \in \bigjoin \Sigma_\inn$,
the product of these measures raised to their weights is at least $\prod_{\delta \in \Delta}
N_\delta^{-w_\delta} \cdot \prod_{\gamma \in \SC} M_\gamma^{-w_\gamma} = 1/B_j$. Hence, from
Theorem~\ref{thm:panda:express} with $B := \lceil B_j \rceil$, the $j$-th DDR has a model
$\Sigma_j^{(j)}$ in which every relation $Q^{(j)}$ has size at most $\lceil B_j \rceil$.
(For the existence of this model, note that every measure is threshold-enumerable when its
non-zero values are stored in a sorted table.) For
each atom $Q(\bm Z) \in \Sigma_\out$, define $Q$ to be the union of the relations $Q^{(j)}$
over all $j \in [m]$ for which $Q(\bm Z) \in \Sigma_j$. Clearly, $|Q| \leq m \cdot \max_{j
\in [m]} \lceil B_j \rceil$. Moreover, for every tuple $\bm t \in \bigjoin \Sigma_\inn$ and every $j \in
[m]$, there is an atom $Q(\bm Z) \in \Sigma_j$ for which $\bm t_{\bm Z} \in Q^{(j)}
\subseteq Q$. Thus, every clause of $f$ is satisfied, which means $f(\bm t_{\Sigma_\out})$
is $\true$.

For the runtime, the uniform measures~\eqref{eqn:uniform:measure} are threshold-enumerable
after we sort the input relations in $O(N \log N)$ time. If the measures given with the
constraints in $\SC$ are also threshold-enumerable, then Theorem~\ref{thm:panda:express}
computes each model $\Sigma_j^{(j)}$ in time $O(B_j \log N)$.
\end{proof}

For example, rule~\eqref{eq:ddr:q1:cnf} is obtained from rule~\eqref{eq:ddr:q1:dnf} by
rewriting its head into the irredundant CNF, which has $m=4$ clauses, and the corresponding
collection of DDRs is~\eqref{eq:ddr:q1:1}--\eqref{eq:ddr:q1:4}. When all input relations
have size at most $N$, each of these four DDRs has $B_j = N^{3/2}$, and thus
rule~\eqref{eq:ddr:q1:dnf} has a model of size $O(N^{3/2})$.

\section{The Tornado Query Plan and Instance-Sensitive Submodular Width}\label{sec:tornado}

This section introduces complexity measures, or {\em costs}, of query plans for answering a
conjunctive query~\eqref{eqn:cq}. A query plan is a program of monotonic-head rules. The
cost of each monotonic-head rule was already derived in Proposition~\ref{prop:mhr:bound}.
Note also that, thanks to the $\mathsf{PANDAExpress}$
algorithm~\cite{DBLP:journals/pacmmod/KhamisNS26}, we can answer the query within the
predicted cost.

The $\mathsf{PANDA}$ query plan is one such program. Since it is known material, we review
it in Section~\ref{sec:panda:plan}, and use it only as a bridge to the $\tornado$ query
plan, which we introduce in Section~\ref{sec:tornado:plan}.

\subsection{The PANDA Query Plan}\label{sec:panda:plan}

This subsection reviews the $\mathsf{PANDA}$ query plan in the language of monotonic-head
rules. It is known
material~\cite{theoretics:13722,DBLP:journals/pacmmod/KhamisNS26}, which serves as a bridge
to the $\tornado$ query plan of Section~\ref{sec:tornado}.

The $\mathsf{PANDA}$ query plan for a CQ~\eqref{eqn:cq} consists of one big monotonic-head
rule, along with a collection of $\bm F$-free-connex acyclic CQs, each of which can be answered in
linear time using Yannakakis's
algorithm~\cite{DBLP:conf/vldb/Yannakakis81,DBLP:conf/csl/BaganDG07}. In particular, the
fact that the CQ can be answered in submodular width
time~\cite{theoretics:13722,DBLP:journals/pacmmod/KhamisNS26} is a corollary of
Proposition~\ref{prop:mhr:bound}.

Recall from Section~\ref{sec:td} that $\td[\bm F]$ denotes the set of all non-redundant
$\bm F$-connex tree decompositions of $Q$. We number them as $(T_i, \chi_i)$ for $i \in
[r]$. For each bag $t \in V(T_i)$ there is a {\em bag atom} $Q_t(\chi_i(t))$, and
$\Sigma_\out$ is the set of all bag atoms. A tree decomposition is represented by the
conjunction of its bag atoms, and we consider the monotonic-head rule whose head is the
disjunction over all $\bm F$-connex tree decompositions:
\begin{align}
  \bigvee_{i \in [r]} \; \bigwedge_{t \in V(T_i)} Q_t(\chi_i(t))
    &\cd \bigwedge_{R(\bm X) \in \Sigma_\inn} R(\bm X).
  \label{eq:mhr:td}
\end{align}
Semantically, a model of this rule guarantees that every tuple satisfying the body satisfies
all the bag atoms of at least one tree decomposition. For instance,
rule~\eqref{eq:ddr:q1:dnf} is this rule for the query $Q_1$, restricted to two of its tree
decompositions.

Note, however, that a model of rule~\eqref{eq:mhr:td} may contain {\em spurious} tuples,
which do not come from any tuple satisfying the body. We remove them by semijoin-reducing
every bag relation with the input relations, in linear time. After this reduction, the
answer to $Q$ is the union of the answers to the $r$ queries $Q(\bm F) \cd \bigwedge_{t \in
V(T_i)} Q_t(\chi_i(t))$, $i \in [r]$, each of which is acyclic and $\bm F$-connex, and thus
can be answered in time linear in the sizes of the model and of the
output~\cite{DBLP:conf/vldb/Yannakakis81,DBLP:conf/csl/BaganDG07}. The semijoin reductions
and these $r$ queries are CQs, which are also special cases of monotonic-head rules.
Therefore, the entire $\mathsf{PANDA}$ query plan is still a collection of monotonic-head
rules.

The head of rule~\eqref{eq:mhr:td} is in DNF. To rewrite it into CNF, we use the
distributivity of $\vee$ over $\wedge$. Let $\bm T$ denote the set of all tuples $\bm t =
(t_1, \dots, t_r)$ where $t_i \in V(T_i)$ is a bag of the tree decomposition $T_i$. We call
such a tuple $\bm t$ a {\em bag selector}, because it selects one bag from each tree
decomposition. Then, the head of rule~\eqref{eq:mhr:td} is equivalent to $\bigwedge_{\bm t
\in \bm T} \bigvee_{i \in [r]} Q_{t_i}(\chi_i(t_i))$, which gives rise to a collection of
DDRs, one for each bag selector:
\begin{align}
  \bigvee_{i \in [r]} Q_{t_i}(\chi_i(t_i))
    &\cd \bigwedge_{R(\bm X) \in \Sigma_\inn} R(\bm X),
    && \bm t \in \bm T.
  \label{eq:mhr:selector}
\end{align}
For each $\bm t \in \bm T$, let $B_{\bm t}$ denote the bound~\eqref{eq:mhr:Bj} for the
DDR~\eqref{eq:mhr:selector}. The clauses of the irredundant CNF are precisely the clauses
indexed by $\bm t \in \bm T$ that are minimal with respect to inclusion. Dropping the
non-minimal clauses does not change the maximum bound, because adding atoms to the head of a
DDR can only decrease its bound. Hence, the quantity $\max_{j \in [m]} B_j$ in
Proposition~\ref{prop:mhr:bound} is equal to
\begin{align}
  \max_{\bm t \in \bm T} B_{\bm t} &= N^{\subw(Q, \Delta, \bm N)},
\end{align}
where $N$ is the input size and $\subw(Q, \Delta, \bm N)$ is the submodular width of $Q$
under the degree constraints $(\Delta, \bm N)$, as defined
in~\cite{DBLP:journals/pacmmod/KhamisNS26}. Proposition~\ref{prop:mhr:bound} thus says that
rule~\eqref{eq:mhr:td} has a model of size $O(N^{\subw(Q, \Delta, \bm N)})$ in data
complexity. Including input processing, $\mathsf{PANDAExpress}$ computes such a model in
time $O((N+N^{\subw(Q,\Delta,\bm N)})\log N)$~\cite{DBLP:journals/pacmmod/KhamisNS26}.
Including evaluation of the output queries, the total runtime is
\[
  O\left(N\log N + N^{\subw(Q,\Delta,\bm N)}\log N + |Q|\right).
\]

\begin{ex}
Consider the Boolean query $Q_1$ from~\eqref{eq:q:boolean:cycle}, where $\bm F = \emptyset$
and every input relation has size at most $N$. Besides the trivial tree decomposition with a
single bag, $\td[\bm F]$ contains two tree decompositions: $T_1$ with bags $\{a,b,c\}$ and
$\{a,d,c\}$, and $T_2$ with bags $\{b,a,d\}$ and $\{b,c,d\}$, with bag atoms $A_1, A_2$ for
$T_1$ and $B_1, B_2$ for $T_2$. Rule~\eqref{eq:mhr:td} specializes to~\eqref{eq:ddr:q1:dnf}.
There are four bag selectors, and the DDRs~\eqref{eq:mhr:selector} specialize to the four
DDRs~\eqref{eq:ddr:q1:1}--\eqref{eq:ddr:q1:4}, which are the clauses of the
CNF~\eqref{eq:ddr:q1:cnf}. Each of them has the bound $B_{\bm t} = N^{3/2}$, and thus
$\subw(Q_1, \Delta, \bm N) = 3/2$. $\mathsf{PANDAExpress}$ computes a model $A_1, A_2, B_1,
B_2$ of rule~\eqref{eq:ddr:q1:dnf} in time $O(N^{3/2} \log N)$. After the semijoin
reduction, the answer to $Q_1$ is the union of the answers to the two acyclic
queries~\eqref{eq:q1:td}, one for each tree decomposition, which are computed in time
$O(N^{3/2})$ using Yannakakis's algorithm.
\label{ex:q1}
\end{ex}

\subsection{Tornado Query Plan}\label{sec:tornado:plan}

In a $\mathsf{PANDA}$ query plan, the main rule (see Section~\ref{sec:panda:plan} for an
overview) is a monotonic-head rule whose body is that of $Q$ and whose head is a DNF formula
with one term for each $\bm F$-connex TD. Writing $\body(Q):=\bigwedge_{R(\bm
X)\in\Sigma_\inn}R(\bm X)$, the rule is
\[
  \bigvee_{T\in\td[\bm F]} \phi_T \cd \body(Q),
  \qquad \text{where}\quad \phi_T := \bigwedge_{t\in V(T)} Q_t(\chi(t)).
\]
Given the input degree constraints
$(\Delta,\bm N)$, $\mathsf{PANDAExpress}$ computes a
model of this rule efficiently.

$\tornado$ generalizes this idea to exploit marginal constraints $(\Psi,\bm M)$ as follows.
It allows the head of a rule to include intermediate TDs that are not $\bm F$-connex (i.e.
they don't contribute directly to the output). The intermediate bag relations can then
appear in the body of a later rule, guarding separator constraints derived from
$(\Psi,\bm M)$ (Definition~\ref{defn:guard}). The set of intermediate TDs is:
\begin{align}
  \calT &:= \td \setminus \td[\bm F].
  \label{eq:calT}
\end{align}

The $\tornado$ plan is organized into $|\calT|+1$ layers, consisting of the following rules:
\begin{center}
\fbox{\begin{minipage}{\dimexpr\linewidth-2\fboxsep-2\fboxrule\relax}
\small
\begin{align}
  \bigvee_{T\in\td[\bm F]} \phi_T^{(i+1)} \vee
  \bigvee_{T\in\calT\setminus\calA} \phi_T^{(i+1)}
    &\cd \body(Q) \wedge \bigwedge_{T\in\calA} \phi_T^{(i)}
    \label{eqn:intermediate:rule}\\[-2pt]
    &\qquad \calA\subseteq\calT,\quad i=|\calA|, \notag\\[4pt]
  Q_t^{(i+1)}(\chi(t))
    &\cd Q_t^{(i)}(\chi(t))
    \label{eqn:carry:over:rule}\\[-2pt]
    &\qquad (T,\chi)\in\td[\bm F]\cup\calT,\quad t\in V(T),\quad
             1\leq i\leq|\calT|, \notag
\end{align}
\end{minipage}}
\end{center}
where $\phi_T^{(i)} := \bigwedge_{t\in V(T)} Q_t^{(i)}(\chi(t))$ is the conjunction of the
bag atoms of $T$ at layer $i$. Each layer has its own copy $Q_t^{(i)}$ of each bag relation.
We say that $T$ \emph{covers} a tuple in $\dom^{\bm V}$ at layer $i$ if the tuple satisfies
the conjunction $\phi_T^{(i)}$.

The \emph{rank} $i=|\calA|$ of rule~\eqref{eqn:intermediate:rule} counts the number of
intermediate TDs in its body. At rank $0$, the body is simply $\body(Q)$, so only the input
degree constraints are available, but any TD in the head can cover a body's satisfying tuple.
At rank $i$, the body uses exactly the $i$ intermediate TDs in $\calA$ and can exploit
the separator constraints they guard (Lemma~\ref{lmm:guard}). For each tuple satisfying the
body, the head may choose any $\bm F$-connex TD or any of the $|\calT|-i$ remaining
intermediate TDs to cover it.

Both rules can contribute tuples to the same bag relation $Q_t^{(i+1)}$. The
\emph{carry-over rule}~\eqref{eqn:carry:over:rule} copies every tuple of $Q_t^{(i)}$
into $Q_t^{(i+1)}$, and the rank-$i$ rules~\eqref{eqn:intermediate:rule} may add new
tuples to it. Thus, if $\bm x$ satisfies the body of the rule for $\calA$, every TD in
$\calA$ still covers $\bm x$ at layer $i+1$. If an intermediate TD $T'\notin\calA$
also covers $\bm x$ there, then
$\bm x$ satisfies the body of the rank-$(i+1)$ rule for $\calA\cup\{T'\}$.
The name $\tornado$ reflects how each successive rule draws another intermediate TD
from the preceding layer into its body, leaving one fewer choice in its head. At the
top rank $|\calT|$, only $\bm F$-connex TDs can cover the tuple. Their bag relations at
layer $|\calT|+1$ are the outputs of the plan.

\begin{ex}
Consider the four-cycle query $Q_3(a,c)$ from~\eqref{eq:q:cycle:ac} with marginal
constraint $(ac,M)$, where $M:=\max\{1,\OUT\}$. Let $T_1$ have bags $abc,adc$, and let $T_2$ have bags $bad,bcd$.
Omitting the trivial one-bag TD, $T_1$ is the only output TD and $T_2$ the only
intermediate TD. The two instances of~\eqref{eqn:intermediate:rule} are
\begin{align}
  \phi_{T_1}^{(1)} \vee \phi_{T_2}^{(1)} &\cd \body(Q_3),
    \label{eqn:q3:rule:0}\\
  \phi_{T_1}^{(2)} &\cd \body(Q_3) \wedge \phi_{T_2}^{(1)}.
    \label{eqn:q3:rule:1}
\end{align}
The first rule may cover a tuple using either TD. In the second rule, the bag relations
of $T_2$ guard the following constraints, obtained from the separators $bcd$ and $abd$,
respectively:
\begin{align}
  h(c) + h(a \mid bd) &\leq \log M, &
  h(a) + h(c \mid bd) &\leq \log M.
  \label{eqn:q3:sc}
\end{align}
The second rule can use both constraints when computing the output bags of $T_1$.
Rule~\eqref{eqn:carry:over:rule} carries the layer-$1$ tuples of each of $T_1$'s bag
relations ($abc$ and $adc$) into its layer-$2$ copy.
Joining the two final bags and projecting onto $ac$ yields $Q_3$.
\label{ex:q3}
\end{ex}

\subsection{Duality for Output Size Bounds}\label{app:duality}

This subsection states the duality result used in Section~\ref{sec:tornado:cost} to define the
instance-sensitive submodular width. Let $(\Delta, \bm N)$ be a set of degree constraints
over the variables $\bm V$, and let $\SC$ be a set of constraints of the
form~\eqref{eqn:separator:constraint}. We write $h
\models (\Delta, \bm N) \wedge \SC$ to denote the fact that $h$ is a polymatroid that
satisfies $h(\delta) \leq \log N_\delta$ for all $\delta \in \Delta$, and $h(\gamma) \leq
\log M_\gamma$ for all $\gamma \in \SC$.

\begin{lmm}
Let $\Sigma_\out$ be a schema over the variables $\bm V$. Then, the optimization problem
\begin{align}
  \min_{\bm \lambda, \bm w} \quad
    & \sum_{\delta \in \Delta} w_\delta \log N_\delta +
      \sum_{\gamma \in \SC} w_\gamma \log M_\gamma
  \label{eqn:duality:primal} \\
  \text{s.t.} \quad
    & \sum_{\bm Z \in \Sigma_\out} \lambda_{\bm Z} \cdot h(\bm Z) \leq
    \sum_{\delta \in \Delta} w_\delta \cdot h(\delta) +
    \sum_{\gamma \in \SC} w_\gamma \cdot h(\gamma)
    \text{ is a Shannon inequality,} \nonumber \\
    & \norm{\bm \lambda}_1 = 1, \quad \bm \lambda \geq \bm 0, \quad \bm w \geq \bm 0 \nonumber
\end{align}
has the same optimal value as the optimization problem
\begin{align}
  \max_{h \models (\Delta, \bm N) \wedge \SC} \quad \min_{\bm Z \in \Sigma_\out} h(\bm Z),
  \label{eqn:duality:dual}
\end{align}
provided that one of them is bounded.
\label{lmm:duality}
\end{lmm}

When $\SC = \emptyset$, Lemma~\ref{lmm:duality} is Lemma~6.2
in~\cite{DBLP:journals/pacmmod/KhamisNS26}, which restates Lemma~6.4
in~\cite{theoretics:13722}. Its proof formulates~\eqref{eqn:duality:dual} as
a linear program over the polymatroids $h$, and shows that~\eqref{eqn:duality:primal} is its
Lagrangian dual, where $w_\delta$ is the multiplier of the constraint $h(\delta) \leq \log
N_\delta$. The same proof holds verbatim when $\SC \neq \emptyset$: every constraint
$h(\gamma) \leq \log M_\gamma$ is a linear constraint on $h$, just like a degree constraint,
and $w_\gamma$ is its multiplier.

\subsection{Instance-Sensitive Submodular Width}
\label{sec:tornado:cost}

The cost of a $\tornado$ plan is the maximum cost of its distribution
rules~\eqref{eqn:intermediate:rule}. To bound one such rule, we apply
Proposition~\ref{prop:mhr:bound} with the input degree constraints and the separator
constraints guarded by the bag relations in its body.

For $T\in\calT$, let $\SC_T$ consist of the separator constraints derived from
$(\Psi,\bm M)$ that $T$ guards (Definition~\ref{defn:guard}). For each
$\gamma_T\in\SC_T$, Lemma~\ref{lmm:guard} constructs threshold-enumerable
sub-probability measures satisfying~\eqref{eqn:guard:separator} from the bag relations
of $T$, provided their join satisfies the marginal constraint underlying $\gamma_T$.
The plan ensures this by semijoin-reducing the bag relations with the input relations
before using them in a rule body. Their join is then a subset of the input join and
inherits its marginal constraints.

Fix $\calA\subseteq\calT$ and consider its distribution rule of rank $i=|\calA|$.
The TDs in its body supply the separator constraints
$\SC_\calA:=\bigcup_{T\in\calA}\SC_T$. We write
$h\models(\Delta,\bm N)\wedge\SC_\calA$ if $h$ is a polymatroid satisfying
$h(\delta)\leq\log_N N_\delta$ for every $\delta\in\Delta$ and
$h(\gamma)\leq\log_N M_\gamma$ for every $\gamma\in\SC_\calA$, where $N$ is the input size.

Index the TDs in the head, $\td[\bm F]\cup(\calT\setminus\calA)$, as $(T_j,\chi_j)$
for $j\in[r]$. A \emph{bag selector} $\bm t=(t_1,\ldots,t_r)$ chooses one bag
$t_j\in V(T_j)$ from each TD. Write $\bm T_\calA:=\prod_{j\in[r]}V(T_j)$ for the set
of selectors. Expanding the head into CNF gives one DDR per selector, with the original
body and head $\bigvee_{j\in[r]}Q_{t_j}^{(i+1)}(\chi_j(t_j))$.

Let $B_{\bm t}$ denote the bound in~\eqref{eq:mhr:Bj} for this DDR, with
$\SC=\SC_\calA$. Taking logarithms to base $N$ gives the optimization
problem~\eqref{eqn:duality:primal}, with output atoms indexed by the selected bags.
The duality result from the $\mathsf{PANDA}$
framework~\cite{theoretics:13722,DBLP:journals/pacmmod/KhamisNS26}
(Lemma~\ref{lmm:duality} in Section~\ref{app:duality}) therefore gives
\begin{align}
  \log_N B_{\bm t} &= \max_{h \models (\Delta, \bm N) \wedge \SC_\calA} \quad
  \min_{j \in [r]} h(\chi_j(t_j)).
  \label{eqn:Bt:dual}
\end{align}
Proposition~\ref{prop:mhr:bound} takes the largest DDR bound among the clauses of the
irredundant CNF. We can take the maximum over all bag selectors: every redundant clause
contains a clause of the irredundant CNF, and adding head atoms can only decrease the
bound. The cost of this distribution rule is thus $\max_{\bm t\in\bm T_\calA}B_{\bm t}$.
Taking the maximum over all $\calA\subseteq\calT$ gives the cost of the plan, whose
base-$N$ logarithm is the following width.

\begin{defn}[Instance-sensitive submodular width]
The {\em instance-sensitive submodular width} of a CQ $Q$, under the degree constraints
$(\Delta, \bm N)$ and the marginal constraints $(\Psi, \bm M)$, is
\begin{align}
  \issubw(Q, \Delta, \bm N, \Psi, \bm M)
    &:= \max_{\calA \subseteq \calT} \quad
    \max_{\bm t \in \bm T_\calA} \quad
    \max_{h \models (\Delta, \bm N) \wedge \SC_\calA} \quad
    \min_{j \in [r]} h(\chi_j(t_j)).
  \label{eqn:is:subw:dual}
\end{align}
\label{defn:issubw}
\end{defn}

Definition~\ref{defn:issubw} expresses the width in terms of the DDRs obtained from
bag selectors. Following~\cite{theoretics:13722,DBLP:journals/pacmmod/KhamisNS26}, we
can express it directly in terms of the head TDs. For fixed $\calA$ and $h$, take the
largest bag value $h(\chi(t))$ in each head TD, then the smallest of these values
over the TDs.

\begin{prop}
The instance-sensitive submodular width can be written as
\begin{align}
  \issubw(Q, \Delta, \bm N, \Psi, \bm M)
    &= \max_{\calA \subseteq \calT} \quad
    \max_{h \models (\Delta, \bm N) \wedge \SC_\calA} \quad
    \min_{(T, \chi) \in \td[\bm F] \cup (\calT \setminus \calA)} \quad
    \max_{t \in V(T)} h(\chi(t)).
  \label{eqn:primal:issubw}
\end{align}
\label{prop:issubw:primal}
\end{prop}
\begin{proof}
Fix $\calA \subseteq \calT$. In~\eqref{eqn:is:subw:dual}, we swap the maximum over $\bm t$
with the maximum over $h$. Then, for a fixed $h$,
\begin{align*}
  \max_{\bm t \in \bm T_\calA} \quad \min_{j \in [r]} h(\chi_j(t_j))
  &= \min_{j \in [r]} \quad \max_{t \in V(T_j)} h(\chi_j(t)),
\end{align*}
because the best bag selector picks from each tree decomposition a bag with the largest
value of $h$.
\end{proof}

\begin{ex}
We continue Example~\ref{ex:q3}, where $\td[\bm F] = \{T_1\}$ and $\calT = \{T_2\}$, and
compute the width of $Q_3$ using~\eqref{eqn:primal:issubw}. Let $N\geq 2$ bound the size
of each input relation, and let $\rho:=\log_N M$, where $M=\max\{1,\OUT\}$.

For $\calA = \emptyset$, there are no separator constraints, and both $T_1$ and $T_2$ are
available. The inner expression of~\eqref{eqn:primal:issubw} is
\begin{align*}
  \max_{h \models (\Delta, \bm N)} \;
  \min\big\{ \max\{h(abc), h(adc)\}, \; \max\{h(bad), h(bcd)\} \big\} &= \frac 3 2,
\end{align*}
which is the submodular width of $Q_1$ (Example~\ref{ex:q1} in
Section~\ref{sec:panda:plan}).

For $\calA = \{T_2\}$, only $T_1$ is available, but $h$ now satisfies the separator
constraints~\eqref{eqn:q3:sc}. We bound $h(abc)$ in two ways:
\begin{align*}
  h(abc) &\leq h(ab) + h(c), \\
  h(abc) &\leq h(abcd) \leq h(bcd) + h(a \mid bd)
          \leq h(bc) + h(cd) - h(c) + h(a \mid bd).
\end{align*}
Adding the first inequality twice to the second, we obtain
\begin{align*}
  3 h(abc) &\leq 2 h(ab) + h(bc) + h(cd) + \big[ h(a \mid bd) + h(c) \big] \leq 4 + \rho.
\end{align*}
By swapping the roles of $b$ and $d$, the same bound holds for $h(adc)$. Hence, the inner
expression is at most $4/3 + \rho/3$; one can verify, by solving the corresponding linear
program, that this bound is tight when $\rho \geq 1/2$. Overall,
\begin{align*}
  \issubw(Q_3, \Delta, \bm N, \Psi, \bm M) &=
  \max\left\{ \frac 3 2, \; \frac 4 3 + \frac \rho 3 \right\},
\end{align*}
and Theorem~\ref{thm:tornado:given} below answers $Q_3$ in time $O((N^{3/2} + N^{4/3} \cdot
\OUT^{1/3}) \log N + \OUT)$, as claimed in Section~\ref{sec:examples}.
For $\OUT=0$, we have $\rho=0$ and the $N^{3/2}$ term dominates.
\label{ex:q3:width}
\end{ex}

The following theorem bounds the runtime of the $\tornado$ query plan when the marginal
constraints are given.

\begin{thm}
Consider a CQ $Q$ of the form~\eqref{eqn:cq}, and an input instance $\Sigma_\inn$ that
satisfies a set of degree constraints $(\Delta, \bm N)$ and a set of marginal constraints
$(\Psi, \bm M)$. Then, the $\tornado$ query plan can be used to answer $Q$ in time
\begin{align}
  O\left(N \log N + N^{\issubw(Q, \Delta, \bm N, \Psi, \bm M)} \log N + \OUT\right)
  \label{eqn:main:runtime}
\end{align}
in data complexity, where $N$ is the input size and $\OUT := |Q|$ is the output size.
\label{thm:tornado:given}
\end{thm}
\begin{proof}
Let $J := \bigjoin \Sigma_\inn$ and $W := N^{\issubw(Q, \Delta, \bm N, \Psi, \bm M)}$. All
the bounds below are in data complexity.

{\em Evaluation order.} We evaluate the rules in increasing order of rank. Before the rules
of rank $i$ are evaluated, the intermediate IDBs at layer $i$ have been fully computed: they
consist of the tuples produced by the rules of rank $i-1$, together with the tuples of the
IDBs at layer $i-1$, by the carry-over rules~\eqref{eqn:carry:over:rule}. We then
semijoin-reduce each of these IDBs with every input relation; after that
the join of the bag relations of any $T \in
\calT$ at layer $i$ is a subset of $J$. In particular, if $T$ is $(\bm Y \cup \bm C)$-connex,
then this join satisfies the marginal constraint $(\bm Y, M_{\bm Y})$.

{\em Cost of one rule.} Consider the rule~\eqref{eqn:intermediate:rule} identified by
$\calA$, and let $N_\calA$ denote the total size of the relations in its body. The body satisfies
the degree constraints $(\Delta, \bm N)$, because it contains $\body(Q)$. For every $T \in
\calA$ and every separator constraint in $\SC_T$, Lemma~\ref{lmm:guard} computes, in time
$O(N_\calA \log N_\calA)$, threshold-enumerable sub-probability measures
satisfying~\eqref{eqn:guard:separator} for every tuple in the join of the bag relations of
$T$, and thus for every tuple satisfying the body. Hence,
Proposition~\ref{prop:mhr:bound} applies with $\SC := \SC_\calA$: we can compute a model of
the rule in which every relation has size $O(\max_{\bm t \in \bm T_\calA} B_{\bm t})$, in
time $O((N_\calA + \max_{\bm t \in \bm T_\calA} B_{\bm t}) \log N)$.

{\em Sizes of the IDBs.} From~\eqref{eqn:Bt:dual} and Definition~\ref{defn:issubw},
$\max_{\bm t \in \bm T_\calA} B_{\bm t} \leq W$ for every $\calA \subseteq \calT$. It
follows by induction on the rank that every intermediate IDB has size $O(W)$. Consequently,
$N_\calA = O(N + W)$ for every $\calA \subseteq \calT$, and all the rules are evaluated,
including the semijoin reductions, in total time $O((N + W) \log N)$.

{\em Correctness.} We claim that, for every tuple $\bm v \in J$, there is a tree
decomposition $T \in \td[\bm F]$ all of whose bag relations contain the corresponding
projections of $\bm v$. To see this, we show by induction on $i$ that either the claim holds
for $\bm v$, or $\bm v$ satisfies the body of some rule of rank $i$. The base case $i = 0$ is
trivial. Suppose that $\bm v$ satisfies the body of the rule identified by $\calA$, with
$|\calA| = i$. Since we computed a model of this rule, either $\bm v$ satisfies
$\phi_T^{(i+1)}$ for some $T \in \td[\bm F]$, or it satisfies $\phi_T^{(i+1)}$ for some $T
\in \calT \setminus \calA$. In the former case, the claim holds, because the carry-over
rules~\eqref{eqn:carry:over:rule} imply that $Q_t^{(i+1)} \subseteq Q_t^{(|\calT|+1)} =
Q_t$ for every output IDB. In the latter case, the carry-over rules imply that $\bm v$
also satisfies $\phi_{T'}^{(i+1)}$ for every $T' \in \calA$, and thus it satisfies the body of the rule
identified by $\calA \cup \{T\}$, which has rank $i+1$. The induction stops at the rule of
rank $|\calT|$, whose head contains only output IDBs.

{\em Output.} Every output IDB has size $O(W)$, because it is the union of the relations
computed by a constant number of rules. We semijoin-reduce the output IDBs with the input
relations, so that the join of the bag relations of every $T \in \td[\bm F]$ is a subset of
$J$. Together with the above claim, the output of $Q$ is the union, over all $T \in \td[\bm
F]$, of the outputs of the queries $Q(\bm F) \cd \phi_T$. Each of these queries is acyclic
and $\bm F$-connex, and thus can be answered in time $O(N + W + \OUT)$ using Yannakakis's
algorithm, as in Section~\ref{sec:panda:plan}.
\end{proof}

When no marginal constraints are given, $\SC_\calA$ is empty for every $\calA$.
Enlarging $\calA$ leaves the feasible polymatroids unchanged and removes TDs from the
minimum in~\eqref{eqn:primal:issubw}. The maximum is therefore attained at $\calA=\calT$,
where the head consists of the $\bm F$-connex TDs. Hence, the
instance-sensitive submodular width is exactly the submodular width $\subw(Q, \Delta, \bm
N)$ of $Q$ under the degree constraints~\cite{DBLP:journals/pacmmod/KhamisNS26}. In this
case, the runtime in Theorem~\ref{thm:tornado:given} is precisely that of the
$\mathsf{PANDAExpress}$ result stated in Section~\ref{sec:panda:plan}. In Section~\ref{sec:implications}, we show that
this width also recovers the known output-sensitive results.

\subsection{Making the Width Truly Instance-Sensitive}
\label{sec:truly:instance:sensitive}

So far, we have assumed that the values $M_{\bm Y}$ of the marginal constraints are given.
This is not a realistic assumption: for example, when $\bm Y = \bm F$, the value $M_{\bm
Y}$ is the output size $\OUT$, which is not known before the query is answered. In this
section, we explain why the $\tornado$ query plan does not need to know these values in
advance: the values it needs can be computed on the fly.

Consider a rule~\eqref{eqn:intermediate:rule}, a tree decomposition $T \in \calA$, and a
separator constraint in $\SC_T$ with $M = M_{\bm Y}$ for some $\bm Y \in \Psi$. When evaluating this
rule, the value $M_{\bm Y}$ is used in two places: to solve the optimization problem in
Proposition~\ref{prop:mhr:bound}, and to define the measure $p_0$ in~\eqref{eqn:sep:pk}. In
the latter, $M_{\bm Y}$ is only a normalizing constant:
inequality~\eqref{eqn:guard:separator} holds by definition for any value of $M_{\bm Y}$, as
long as $p_0$ is a sub-probability measure. Hence, in place of $M_{\bm Y}$, we can use the
smallest normalizing constant for which $p_0$ is a sub-probability measure, namely
\begin{align}
  S &:= \sum_{\bm y_0 \in \pi_{\bm Y_0} J_T} \;
    \max_{\substack{\bm c \in \pi_{\bm C} J_T \\ \pi_{\bm Y_0} \bm c = \bm y_0}} \;
    \prod_{i=1}^k \degree_{J_T}(\bm Y_i \mid \bm C_i = \bm c_i),
  \label{eqn:normalizing:constant}
\end{align}
where $J_T$ denotes the join of the bag relations of $T$ after they are semijoin-reduced
with the input relations, the degrees are taken with respect to $J_T$, and we use the
shorthand~\eqref{eqn:sep:shorthand} with respect to $\calH_T$. From the proof of
Lemma~\ref{lmm:separator}, $S$ is at most the size of the projection of $J_T$ onto $\bm Y$,
which is at most $|\pi_{\bm Y} \bigjoin \Sigma_\inn|$. Moreover, $S$ can be computed from
the factorized representation of $p_0$ in the proof of Lemma~\ref{lmm:guard}, by
eliminating the variables $\bm Y_0$ over the sum-product semiring.

The bag relations of $T$ in the body of the rule are intermediate IDBs at layer $|\calA|$,
which are fully computed before any rule of rank $|\calA|$ is evaluated. Therefore, we
evaluate the program one layer at a time: before evaluating the rules of a given rank, we
compute the value $S$ for every separator constraint guarded by the intermediate IDBs at
that layer, and then solve the optimization problems for these rules with $S$ in place of
$M_{\bm Y}$.

Consequently, the $\tornado$ query plan does not need the vector $\bm M$ at all; it only
needs the collection $\Psi$. This motivates the following width measure, which depends on
the input instance $\Sigma_\inn$ instead of on $\bm M$:
\begin{align}
  \issubw(Q, \Delta, \bm N, \Psi) &:= \issubw(Q, \Delta, \bm N, \Psi, \bm M^*),
  && \text{where } M^*_{\bm Y} := \left|\pi_{\bm Y} \bigjoin \Sigma_\inn\right|
  \text{ for all } \bm Y \in \Psi.
  \label{eqn:is:subw:instance} \\
  \issubw(Q, \Delta, \bm N) &:= \issubw(Q, \Delta, \bm N, 2^{\bm V}).
  \label{eqn:is:subw:full}
\end{align}
Since $S \leq M^*_{\bm Y}$, and since the size bound in Proposition~\ref{prop:mhr:bound} can
only decrease when the values $M_{\bm Y}$ decrease, Theorem~\ref{thm:tornado:given} implies
the main result of this paper.

\begin{thm}
Consider a CQ $Q$ of the form~\eqref{eqn:cq}, an input instance $\Sigma_\inn$ that satisfies
a set of degree constraints $(\Delta, \bm N)$, and a collection $\Psi \subseteq 2^{\bm V}$.
Then, the $\tornado$ query plan can be used to answer $Q$ in time
\begin{align}
  O\left(N \log N + N^{\issubw(Q, \Delta, \bm N, \Psi)} \log N + \OUT\right)
\end{align}
in data complexity, where $N$ is the input size and $\OUT := |Q|$ is the output size.
\label{thm:main}
\end{thm}

The width~\eqref{eqn:is:subw:instance} can only improve when we add more sets to $\Psi$.

\begin{prop}
Let $\Psi' \subseteq \Psi \subseteq 2^{\bm V}$. Then, $\issubw(Q, \Delta, \bm N, \Psi) \leq
\issubw(Q, \Delta, \bm N, \Psi')$.
\label{prop:issubw:monotone}
\end{prop}
\begin{proof}
Let $\SC'_T$ denote the sets of separator constraints defined with respect to $\Psi'$
instead of $\Psi$. Then, $\SC'_T \subseteq \SC_T$ for every $T \in \calT$. Fix any $\calA
\subseteq \calT$. Since $\SC'_\calA \subseteq \SC_\calA$, every polymatroid $h \models
(\Delta, \bm N) \wedge \SC_\calA$ also satisfies $h \models (\Delta, \bm N) \wedge
\SC'_\calA$. Hence,
\begin{align*}
  & \max_{h \models (\Delta, \bm N) \wedge \SC_\calA} \quad
  \min_{(T, \chi) \in \td[\bm F] \cup (\calT \setminus \calA)} \quad
  \max_{t \in V(T)} h(\chi(t)) \\
  &\qquad\leq
  \max_{h \models (\Delta, \bm N) \wedge \SC'_\calA} \quad
  \min_{(T, \chi) \in \td[\bm F] \cup (\calT \setminus \calA)} \quad
  \max_{t \in V(T)} h(\chi(t)) \\
  &\qquad\leq \issubw(Q, \Delta, \bm N, \Psi'),
\end{align*}
where the last inequality follows from~\eqref{eqn:primal:issubw}. Taking the maximum over
all $\calA \subseteq \calT$ completes the proof.
\end{proof}
In particular, for every $\Psi \subseteq 2^{\bm V}$, we have the following hierarchy:
\begin{align}
  \issubw(Q, \Delta, \bm N)
  \;\leq\; \issubw(Q, \Delta, \bm N, \Psi)
  \;\leq\; \issubw(Q, \Delta, \bm N, \emptyset)
  \;=\; \subw(Q, \Delta, \bm N).
  \label{eqn:issubw:hierarchy}
\end{align}
The submodular width is the largest width in this hierarchy. The smallest one, obtained
with $\Psi = 2^{\bm V}$, has no parameters other than the query, the degree constraints, and
the input instance itself; in this sense, it is truly instance-sensitive.

\section{Implications}\label{sec:implications}

Suppose that $Q$ is an acyclic CQ, and that the only input statistics are the cardinality
constraints stating that every input relation has size at most $N$. In this setting,
Hu~\cite{DBLP:journals/pacmmod/Hu25} showed that $Q$ can be answered in time $O(N \cdot
\OUT^{1 - 1/\fnfhtw(Q)} + \OUT)$, where $\fnfhtw(Q)$ is the free-connex fractional hypertree
width of $Q$ (Section~\ref{sec:related:output:sensitive}). In this section, we show that the
same runtime follows from Theorem~\ref{thm:main}, up to a $\log N$ factor. We start with an
example.

\subsection{An example}\label{sec:acyclic:example}

Consider the query $Q_2$ from~\eqref{eq:q:path}, where $\bm F = \{a,b,c,d\}$ and
$\fnfhtw(Q_2) = 2$, and let $\Psi = \{\bm F\}$ and $\rho := \log_N \OUT$. The cardinality
constraints say that $h(abx)$, $h(bxy)$, $h(xyc)$, and $h(ycd)$ are at most $1$. The set
$\td[\bm F]$ contains the tree decomposition $T_1$ with bags $\{a,b,x,c,d\}$ and
$\{b,x,y,c,d\}$, and the tree decomposition $T_2$ with bags $\{a,b,x,y,c\}$ and
$\{a,b,y,c,d\}$. The following TDs are in $\calT$ (among others):
\begin{itemize}
  \item $T_3$, with bags $\{a,b,x\}$, $\{b,x,y\}$, $\{x,y,c\}$, and $\{y,c,d\}$, is the
  query itself. With the separator set $\{a,b,x,y\}$, it guards the separator constraint from
  Example~\ref{ex:q2:sc}:
  \begin{align}
    h(cd \mid xy) + h(ab) &\leq \rho.
    \label{eqn:path:sc:1}
  \end{align}
  \item $T_4$, with bags $\{a,b,x\}$ and $\{b,x,y,c,d\}$. With the separator set $\{a,b,x\}$, it
  guards the separator constraint
  \begin{align}
    h(cd \mid bx) + h(ab) &\leq \rho.
    \label{eqn:path:sc:2}
  \end{align}
\end{itemize}

We bound the width using~\eqref{eqn:primal:issubw}. Fix $\calA \subseteq \calT$ and a
polymatroid $h \models (\Delta, \bm N) \wedge \SC_\calA$. It is sufficient to find a tree
decomposition in $\td[\bm F] \cup (\calT \setminus \calA)$ in which every bag $\bm B$
satisfies $h(\bm B) \leq 1 + \rho/2$. If $T_3 \notin \calA$, then we pick $T_3$: its
bags are input atoms, and thus $h(\bm B) \leq 1$. Otherwise, $h$
satisfies~\eqref{eqn:path:sc:1}, and there are two cases:
\begin{itemize}
  \item $h(ab) \leq \rho/2$. We pick $T_2$, because $h(abxyc) \leq h(xyc) + h(ab) \leq 1 +
  \rho/2$ and, similarly, $h(abycd) \leq h(ycd) + h(ab) \leq 1 + \rho/2$.
  \item $h(ab) > \rho/2$. Then,~\eqref{eqn:path:sc:1} implies $h(cd \mid xy) < \rho/2$. If
  $T_4 \notin \calA$, then we pick $T_4$, because $h(abx) \leq 1$ and $h(bxycd) \leq h(bxy)
  + h(cd \mid xy) < 1 + \rho/2$. If $T_4 \in \calA$, then $h$ also
  satisfies~\eqref{eqn:path:sc:2}, which implies $h(cd \mid bx) < \rho/2$. We pick $T_1$,
  because $h(abxcd) \leq h(abx) + h(cd \mid bx) < 1 + \rho/2$ and $h(bxycd) \leq h(bxy) +
  h(cd \mid bx) < 1 + \rho/2$.
\end{itemize}
Hence, $\issubw(Q_2, \Delta, \bm N, \{\bm F\}) \leq 1 + \rho/2$, and
Theorem~\ref{thm:main} answers $Q_2$ in time $O(N \cdot \OUT^{1/2} \log N + \OUT)$. By
Proposition~\ref{prop:issubw:monotone}, the same holds for every $\Psi$ that contains $\bm
F$.

In English, the case analysis traces the steps of the $\tornado$ plan. The plan first
materializes the query itself as $T_3$, in linear time. With $T_3$ in the body, either
$(a,b)$ has few values, in which case $T_2$ is cheap, or $(c,d)$ has a small degree given
$(x,y)$, in which case $T_4$ is cheap. With $T_4$ in the body as well, $(c,d)$ also has a
small degree given $(b,x)$, and thus $T_1$ is cheap. Note that the plan is derived from the
definition of the width alone: it is not told that $Q_2$ is acyclic, and it does not know
$\OUT$.

\subsection{Acyclic queries}\label{sec:acyclic:general}

The bound for $Q_2$ is not an accident. The following corollary shows that it holds for
every acyclic query.

\begin{cor}
Let $Q$ be an acyclic CQ of the form~\eqref{eqn:cq}, let $(\Delta, \bm N)$ be the
cardinality constraints stating that every input relation has size at most $N$, and let $k
:= \fnfhtw(Q)$. Then,
\begin{align}
  \issubw(Q, \Delta, \bm N, 2^{\bm F}) &\leq 1 + \frac{k-1}{k} \cdot \log_N \OUT.
  \label{eqn:acyclic:issubw}
\end{align}
\label{cor:acyclic}
\end{cor}
\begin{proof}
Let $\rho := \log_N \OUT$. We bound the width using the characterization in
Proposition~\ref{prop:issubw:primal}, where the separator constraints are defined with
respect to $\Psi = 2^{\bm F}$. By~\eqref{eqn:primal:issubw}, it is
sufficient to prove the following claim: for every $\calA \subseteq \calT$ and every
polymatroid $h \models (\Delta, \bm N) \wedge \SC_\calA$, there exists a tree decomposition
$(T, \chi) \in \td[\bm F] \cup (\calT \setminus \calA)$ such that
\begin{align}
  h(\chi(t)) &\leq 1 + \frac{k-1}{k} \cdot \rho,
  && \text{for every bag } t \in V(T).
  \label{eqn:acyclic:claim}
\end{align}

We first prove the claim when $Q$ is $\exists$-connected (i.e.,
when $m = 1$ in Definition~\ref{defn:exists:connected}). Let $\calJ$ be a join tree
of $Q$. Every node $u \in V(\calJ)$ is an atom of $Q$; let $\vars(u)$ denote its set of
variables. By Lemma~\ref{lmm:exists:connected}(v), there is a set $L \subseteq V(\calJ)$ of
$k$ nodes whose variables together contain all the free variables, i.e., $\bm F \subseteq
\bigcup_{\ell \in L} \vars(\ell)$. For each $\ell \in L$, let $\bm F_\ell := \vars(\ell)
\cap \bm F$. We consider two cases.

\paragraph*{Case 1.}
Suppose $h(\bm F_\ell) \leq \rho/k$ for every $\ell \in L$.

We construct a tree decomposition $(T_\ell, \chi_\ell)$, one for each $\ell \in L$, in the
following way. Think of the join tree $\calJ$ as being rooted at $\ell$. For each node $u
\in V(\calJ)$ of the join tree, let $\bm F_{u,\ell}$ denote the set of free variables under
the subtree of $\calJ$ rooted at $u$. Then, in the tree decomposition $(T_\ell, \chi_\ell)$,
for each node $u \in V(\calJ)$ there is a bag $\chi_\ell(u) := \vars(u) \cup \bm
F_{u,\ell}$. It is not hard to check that the TD $(T_\ell, \chi_\ell)$ is $\bm
F$-free-connex.

Pick an arbitrary $\ell \in L$. We show that the tree decomposition $T_\ell$
satisfies~\eqref{eqn:acyclic:claim}. To see this, for every node $u \in V(\calJ)$, note that
\begin{align}
  h(\chi_\ell(u)) &\leq h(\vars(u)) + h(\bm F_{u,\ell} \setminus \vars(u))
  \leq h(\vars(u)) + \sum_{\ell' \in L \setminus \{\ell\}} h(\bm F_{\ell'})
  \leq 1 + \frac{k-1}{k} \cdot \rho.
\end{align}
The second inequality holds because no variable in $\bm F_{u,\ell} \setminus \vars(u)$
belongs to $\bm F_\ell$: such a variable occurs in a node under $u$, and thus if it were
also in $\vars(\ell)$, then it would be in $\vars(u)$ by the running intersection property.

\paragraph*{Case 2.}
Suppose $h(\bm F_\ell) > \frac{\rho}{k}$ for some node $\ell \in L$.

As in Case 1, we think of $\calJ$ as being rooted at $\ell$, and let $\child_\ell(u)$ denote
the set of children of a node $u$. We define a special family of tree decompositions in
$\td[\bm F] \cup \calT$, called the {\em essential tree decompositions}, as follows. Each
member of the essential family is identified by a subtree $H$ of (the join tree) $\calJ$,
where $H$ is either empty or contains the node $\ell$.

The essential tree decomposition corresponding to the subtree $H$, denoted by $T_H$, is
constructed as follows. For every node $u \in V(\calJ) \setminus V(H)$, there is a bag
$\vars(u) \cup \bm F_{u,\ell}$; and, for every node $u \in V(H)$, there is a bag $\vars(u)$.
In other words, $T_H$ retains the bags of $\calJ$ that correspond to nodes in $H$, and adds
$\bm F_{u, \ell}$ to the bags of the nodes $u$ of the join tree outside $H$. Note that, when
$H$ is empty, $T_H$ is the tree decomposition $T_\ell \in \td[\bm F]$ from Case 1. Let $\bm
C_H := \bigcup_{u \in V(H)} \vars(u)$ denote the set of all the variables in the sub-tree
$H$. It is not hard to see that $T_H$ is a $(\bm Y \cup \bm C_H)$-connex tree decomposition,
for every $\bm Y \subseteq \bm F$.

Suppose that $H$ is not empty, and let $u$ be a leaf of $H$. Consider the marginal
constraint on
$\bm Y := \bm F_\ell \cup (\bm F_{u,\ell} \setminus \vars(u))$ and the separator set $\bm C_H$.
(Note that $\bm Y \subseteq \bm F$, and this is where we use the fact that the width we
are bounding is $\issubw(Q,\Delta,\bm N, 2^{\bm F})$.)
Then,
$\bm Y \cap \bm C_H = \bm F_\ell$, and $T_H$ guards the separator constraint
\begin{align}
  h(\bm F_\ell) + \sum_{w \in \child_\ell(u)}
  h(\bm F_{w,\ell} \mid \vars(w) \cap \vars(u)) &\leq \rho.
  \label{eqn:acyclic:sc}
\end{align}
In particular, if $T_H \in \calA$, then $h$ satisfies~\eqref{eqn:acyclic:sc}, which implies
\begin{align}
  h(\bm F_{u,\ell} \mid \vars(u))
  &\leq \sum_{w \in \child_\ell(u)} h(\bm F_{w,\ell} \mid \vars(u))
  \nonumber \\
  &\leq \sum_{w \in \child_\ell(u)}
    h(\bm F_{w,\ell} \mid \vars(w) \cap \vars(u))
  \leq \rho - h(\bm F_\ell) \leq \frac{k-1}{k} \cdot \rho.
  \label{eqn:acyclic:key}
\end{align}

Now, let $H$ be a maximal subtree of $\calJ$, empty or containing $\ell$, such that $T_H
\notin \calA$. Such a subtree exists, because $T_\emptyset \in \td[\bm F]$ is not in
$\calA$. We claim that $T_H$ satisfies~\eqref{eqn:acyclic:claim}. If $H$ contains all nodes
of $\calJ$, then the bags of $T_H$ are the same as the bags of the join tree $\calJ$, and so
$h(\bm B) \leq 1$ for all such bags $\bm B$. If $H$ does not contain all nodes of $\calJ$,
let $u$ be any node in $\calJ$ but not in $H$. It is sufficient to show that $h(\bm
F_{u,\ell} \mid \vars(u)) \leq \frac{k-1}{k} \cdot \rho$, because this will imply the
desired bound on $h(\vars(u) \cup \bm F_{u,\ell})$. Let $H'$ be the tree constructed from
$H$ by adding to $H$ all the nodes of $\calJ$ on the path from $\ell$ to $u$. Then, $T_{H'}
\in \calA$ by the maximality of $H$, and $u$ is a leaf of $H'$. Hence, $h$
satisfies~\eqref{eqn:acyclic:key}.

\paragraph*{The general case.}
Now, suppose that $Q$ is not $\exists$-connected, and let $Q_1, \ldots, Q_m$ be its
$\exists$-connected subqueries (Definition~\ref{defn:exists:connected}). Let $\td_i[\bm
F_i]$ and $\calT_i$ denote the sets $\td[\bm F_i]$ and~\eqref{eq:calT} defined for $Q_i$. It
is straightforward to verify that, if $T_i$ guards a separator constraint of $Q_i$, then
every stitching that includes $T_i$ guards the same constraint, because the variables that
$Q_i$ shares with another subquery all occur in one atom of $Q_i$.

Let $\calA_i$ be the set of all $T_i \in \calT_i$ for which $\calA$ contains a stitching
that includes $T_i$. Then, $h$ satisfies the separator constraints guarded by the tree
decompositions in $\calA_i$. Since $\fnfhtw(Q_i) \leq k$ by
Lemma~\ref{lmm:exists:connected}(iv), the reasoning above gives a tree decomposition $T_i
\in \td_i[\bm F_i] \cup (\calT_i \setminus \calA_i)$ whose bags $\bm B$ all satisfy $h(\bm
B) \leq 1 + \frac{k-1}{k} \cdot \rho$. Let $T$ be a stitching of $(T_i)_{i \in [m]}$, with
redundant bags merged. Then, $T$ satisfies~\eqref{eqn:acyclic:claim}. If $T_i \in \td_i[\bm
F_i]$ for every $i \in [m]$, then $T \in \td[\bm F]$ by
Lemma~\ref{lmm:exists:connected}(ii); otherwise, $T \in \calT \setminus \calA$.
\end{proof}

\subsection{Cyclic queries}\label{sec:acyclic:cyclic}

Corollary~\ref{cor:acyclic} also has a consequence for queries that are not acyclic. Let
$\overline Q$ denote the full CQ with the same body as $Q$, i.e., the CQ whose set of free
variables is $\bm V$, and let $w := \subw(\overline Q, \Delta, \bm N)$. Deep et
al.~\cite[Section 6.3]{DBLP:journals/pacmmod/DeepZFK24} suggested the following approach
to answer $Q$. First, run $\mathsf{PANDA}$ on $\overline Q$; with $\mathsf{PANDAExpress}$,
this takes time $O(N^w \log N)$, and produces bag relations of size $O(N^w)$ for the tree
decompositions in $\td[\bm V]$, such that every tuple in the join of the input relations
satisfies all the bag atoms of at least one tree decomposition. Second, every tree
decomposition $(T, \chi) \in \td[\bm V]$ defines an acyclic query
\begin{align}
  Q_T(\bm F) &\cd \bigwedge_{t \in V(T)} Q_t(\chi(t)),
  \label{eqn:QT}
\end{align}
which is answered with an output-sensitive algorithm for acyclic queries. The output of $Q$
is the union of the outputs of these queries. With the algorithm of
Hu~\cite{DBLP:journals/pacmmod/Hu25}, the total runtime is $O(N^w \log N + N^w \cdot
\OUT^{1-1/k} + \OUT)$, where $k$ is the largest value of $\fnfhtw(Q_T)$ over all the tree
decompositions. The following corollary shows that, up to a $\log N$ factor, the $\tornado$
query plan is never worse than this approach.

\begin{cor}
Let $Q$ be a CQ of the form~\eqref{eqn:cq}, let $(\Delta, \bm N)$ be a set of degree
constraints, let $w := \subw(\overline Q, \Delta, \bm N)$, and let $k := \max_{(T, \chi)
\in \td[\bm V]} \fnfhtw(Q_T)$, where $Q_T$ is the query~\eqref{eqn:QT}. Then,
\begin{align}
  \issubw(Q, \Delta, \bm N, 2^{\bm F}) &\leq w + \frac{k-1}{k} \cdot \log_N \OUT.
  \label{eqn:cyclic:issubw}
\end{align}
\label{cor:cyclic}
\end{cor}
The proof is the same as that of Corollary~\ref{cor:acyclic}, applied to an acyclic query
$Q_T$ whose bags $\bm B$ all satisfy $h(\bm B) \leq w$, with the cardinality bound $h(\bm X)
\leq 1$ for the atoms $R(\bm X)$ replaced by $h(\bm B) \leq w$ for the bags of $T$.

The inequality~\eqref{eqn:cyclic:issubw} can be strict. For the query $Q_3$
from~\eqref{eq:q:cycle:ac}, we have $w = 3/2$ and $k = 2$, and thus the right-hand side
of~\eqref{eqn:cyclic:issubw} is $3/2 + \rho/2$, where $\rho := \log_N \OUT$. On the other
hand, Example~\ref{ex:q3:width} shows that the instance-sensitive submodular width of $Q_3$
is at most $\max\{3/2, 4/3 + \rho/3\}$, which is strictly smaller whenever $\rho > 0$.
Hence, the $\tornado$ query plan is strictly better than the above approach.

\section{Further Examples}\label{app:examples}

This section analyzes two examples (Figure~\ref{fig:example-queries}) whose runtimes depend on $\OUT$, illustrating the
non-triviality of the instance-sensitive submodular width. By Theorem~\ref{thm:main}, the
first example leads to a runtime of $\tilde O(N^{3/2} \cdot \OUT^{1/6} + N^{5/4} \cdot
\OUT^{1/2} + N \cdot \OUT^{2/3})$ (Proposition~\ref{prop:hexagon}), and the second to a
runtime of $\tilde O(N^{3/2} \cdot \OUT^{1/3} + N \cdot \OUT^{2/3})$
(Proposition~\ref{prop:fat-triangle}).

\subsection{The hexagon query}\label{sec:hexagon}
\begin{prop}
Let $Q$ be the hexagon CQ (Figure~\ref{fig:hexagon}):
\begin{equation}
    \label{ex:hexagon}
    Q(b,d,f) \cd R(a,b,c) \wedge S(c,d,e) \wedge T(a,e,f)
\end{equation}
Let $(\Delta, \bm N)$ be the
cardinality constraints stating that every input relation has size at most $N$, and $\rho := \log_N \OUT$. Then,
\begin{align}
  \issubw(Q, \Delta, \bm N, \{\bm F\}) & \leq \max\left\{\frac{3}{2} + \frac{\rho}{6}, \frac{5}{4} + \frac{\rho}{2}, 1+ \frac{2\rho}{3}\right\}.
  \label{eqn:hexagon:issubw}
\end{align}
\label{prop:hexagon}
\end{prop}

\begin{figure}
\centering
\begin{subfigure}[b]{0.48\textwidth}
\centering
\begin{tikzpicture}[
scale=.5, every node/.style={scale=0.8},
  bound/.style={circle, minimum size=12pt, inner sep=0pt},
  free/.style={circle, minimum size=12pt, inner sep=0pt, fill=gray!60}
]
  \def\r{2.6}\def\w{0.45}
  \foreach \rot in {0,-120,120}{
    \begin{scope}[rotate=\rot]
      \draw[thick]
        ([shift={(240:\w)}]90:\r) arc[start angle=240, end angle=60, radius=\w]
        -- ([shift={(60:\w)}]30:\r)
        arc[start angle=60, end angle=0, radius=\w]
        -- ([shift={(0:\w)}]-30:\r)
        arc[start angle=0, end angle=-180, radius=\w]
        -- ([shift={(210:{\w/0.8660254})}]30:\r)
        -- cycle;
    \end{scope}
  }
  \node[bound] at (90:\r)   {$a$};
  \node[free]  at (30:\r)   {$b$};
  \node[bound] at (-30:\r)  {$c$};
  \node[free]  at (-90:\r)  {$d$};
  \node[bound] at (-150:\r) {$e$};
  \node[free]  at (150:\r)  {$f$};
  \node at (30:3.7)  {$R$};
  \node at (-90:3.7) {$S$};
  \node at (150:3.7) {$T$};
\end{tikzpicture}
\caption{The hexagon query from Eq.~\eqref{ex:hexagon}. The corresponding $\issubw$ is given by Eq.~\eqref{eqn:hexagon:issubw}.}
\label{fig:hexagon}
\end{subfigure}
\hfill
\begin{subfigure}[b]{0.48\textwidth}
\centering
\begin{tikzpicture}[
scale=.5, every node/.style={scale=0.8},
  bound/.style={circle, minimum size=12pt, inner sep=0pt},
  free/.style={circle, minimum size=12pt, inner sep=0pt, fill=gray!60}
]
  \def\ri{2.0}\def\ro{4.2}\def\w{0.45}
  \foreach \rot in {0,-120,120}{
    \begin{scope}[rotate=\rot, shift={(90:\ri)}, rotate=-60]
      \draw[thick] (0,-\w) -- ({\ri*sqrt(3)},-\w)
        arc[start angle=-90, end angle=90, radius=\w] -- (0,\w)
        arc[start angle=90, end angle=270, radius=\w] -- cycle;
    \end{scope}
    \begin{scope}[rotate=\rot, shift={(90:\ri)}, rotate=90]
      \draw[thick] (0,-\w) -- ({\ro-\ri},-\w)
        arc[start angle=-90, end angle=90, radius=\w] -- (0,\w)
        arc[start angle=90, end angle=270, radius=\w] -- cycle;
    \end{scope}
  }
  \node[bound] at (90:\ri)   {$x$};
  \node[bound] at (-30:\ri)  {$y$};
  \node[bound] at (210:\ri)  {$z$};
  \node[free]  at (90:\ro)   {$a$};
  \node[free]  at (-30:\ro)  {$b$};
  \node[free]  at (210:\ro)  {$c$};
  \node at (30:2.3)  {$R$};
  \node at (-90:2.3) {$S$};
  \node at (150:2.3) {$T$};
  \node at ($(90:3.1)+(0:1)$)     {$U$};
  \node at ($(-30:3.1)+(-120:1)$) {$V$};
  \node at ($(210:3.1)+(120:1)$)  {$W$};
\end{tikzpicture}
\caption{The query from Eq.~\eqref{ex:fat-triangle}.
The corresponding $\issubw$ is given by Eq.~\eqref{eqn:fat-triangle:issubw}.}
\label{fig:fat-triangle}
\end{subfigure}
\caption{Two example queries from Section~\ref{app:examples}. Free variables are \colorbox{gray!60}{shaded}.}
\label{fig:example-queries}
\end{figure}

\begin{proof}
We give names to the following sets of variables for convenience:
\[
\begin{array}{c|ccc}
i&b&d&f\\ \hline
R_i&abc&cde&aef\\
H_i&acdef&abcef&abcde\\
O_i&abcdf&bcdef&abdef
\end{array}
\]
Define
\begin{align}
D_b=h(b)+h(df\mid ac),\quad
D_d=h(d)+h(bf\mid ce),\quad
D_f=h(f)+h(bd\mid ae),
\label{eqn:Di}
\end{align}
and (where one of the terms can be a non-conditional term)
\begin{align}
E=h(b\mid ac)+h(d\mid ce)+h(f\mid ae).
\label{eqn:E}
\end{align}
In particular, given these names, all the relevant TDs are summarized below:
\begin{itemize}
    \item the input relations to the query are $R_b = R(a,b,c)$, $R_d = S(c,d,e)$, and $R_f = T(e,f,a)$.
    \item the three $\bm F$-free-connex TDs are $H_i - O_i$ for $i \in \{b,d,f\}$.
    \item for each $i \in \{b,d,f\}$, the $D_i \leq \rho$ separator constraint is guarded
    by the TD $R_i - H_i$. Recall that the expressions $D_b, D_d, D_f$ were defined in~\eqref{eqn:Di}.
    Denote these TDs as $T_i$, for $i \in \{b,d,f\}$.
    \item finally, the TD where $R_b, R_d, R_f$ are connected to the core $ace$ is the one
    that guards the constraint $E \leq \rho$, where $E$ was defined in~\eqref{eqn:E}.
    Denote this TD as $T_E$.
\end{itemize}
The 8 Shannon inequalities are as follows:
\begin{align}
\frac{h(H_b)+h(H_d)+h(H_f)}{3}
&\le \frac12(R_b+R_d+R_f)+\frac16E.
&& \frac 3 2 + \frac 1 6 \rho \label{eqn:one:next} \\
\frac{h(O_d)+h(H_b)+h(H_f)}{3}
&\le \frac13R_b+\frac23R_d+\frac13R_f+\frac13D_d,
&& \frac 4 3 + \frac \rho 3 \label{eqn:four:one:next}\\
\frac{h(H_d)+h(H_b)+h(O_f)}{3}
&\le \frac13R_b+\frac13R_d+\frac23R_f+\frac13D_f,
&& \frac 4 3 + \frac \rho 3 \label{eqn:four:two:next}\\
\frac{h(H_d)+h(O_b)+h(H_f)}{3}
&\le \frac23R_b+\frac13R_d+\frac13R_f+\frac13D_b,
&& \frac 4 3 + \frac \rho 3 \label{eqn:four:next}\\
\frac{h(O_d)+h(O_b)+h(O_f)}{3}
&\le \frac13(R_b+R_d+R_f)+\frac13(D_d+D_f),
&& 1 + \frac 2 3 \rho \label{eqn:two:next}\\
\frac{h(O_d)+h(H_b)+h(O_f)}{3}
&\le \frac14R_b+\frac12R_d+\frac12R_f+\frac14(D_d+D_f),
&& \frac 5 4 + \frac \rho 2 \\
\frac{h(O_d)+h(O_b)+h(H_f)}{3}
&\le \frac12R_b+\frac12R_d+\frac14R_f+\frac14(D_b+D_d),
&& \frac 5 4 + \frac \rho 2 \label{eqn:three:prior}\\
\frac{h(H_d)+h(O_b)+h(O_f)}{3}
&\le \frac12R_b+\frac14R_d+\frac12R_f+\frac14(D_b+D_f),
&& \frac 5 4 + \frac \rho 2 \label{eqn:three:next}
\end{align}

Now, fix $\calA \subseteq \calT$ and a polymatroid $h$ satisfying the input degree
constraints and the separator constraints guarded by any tree decomposition in $\calA$.
If $T_E \notin \calA$, then we can materialize
its bags, with cost $\frac{3}{2}$; thus, we can assume $T_E \in \calA$.
If $T_i \in \calA$
for all $i \in \{b,d,f\}$, then the minimum cost of one $\bm F$-free-connex TD is derived following inequalities~\eqref{eqn:one:next}--\eqref{eqn:three:next}.

Thus,
it remains to consider the case where there are some $T_i \notin \calA$ for $i \in
\{b,d,f\}$; and, for all such $T_i$, we have $h(H_i) > \issubw$; otherwise, we can bound the cost of $T_i$ by $\issubw$.
The inequalities~\eqref{eqn:one:next}--\eqref{eqn:three:next} above are then used for
case analysis:
\begin{itemize}
\item Suppose $T_b, T_d, T_f$ are all {\em not} in $\calA$, then~\eqref{eqn:one:next}
implies that one of the $h(H_i)$ must be at most $\issubw$, and thus one of the TDs $T_i$
has cost at most $\issubw$;
\item Next, suppose $T_d \in \calA$ and $T_b, T_f$ are not in $\calA$. Then, from
$h(H_b) > \issubw$ and $h(H_f) > \issubw$, and from~\eqref{eqn:one:next} and
from~\eqref{eqn:four:one:next} we have both $h(H_d)$ and $h(O_d)$ are at most $\issubw$.
This means the $\bm F$-connex TD $H_d - O_d$ has cost at most $\issubw$.
\item Next, suppose $T_b, T_d \in \calA$ and $T_f$ is not in $\calA$. Then, from
$h(H_f) > \issubw$, and from \eqref{eqn:one:next}\eqref{eqn:four:one:next}\eqref{eqn:four:next}\eqref{eqn:three:prior}, we have $\min\{h(H_b), h(H_d)\} \le \issubw$, $\min\{h(H_b), h(O_d)\} \le \issubw$, $\min\{h(H_d), h(O_b)\} \le \issubw$ and $\min\{h(O_b), h(O_d)\} \le \issubw$. Therefore, either $H_d-O_d$ or $H_b-O_b$ has cost at most $\issubw$.
\end{itemize}
Combining all cases proves our claim.
\end{proof}

\subsection{Triangle and $3$-edges}\label{sec:fat-triangle}

\begin{prop}
Let $Q$ be the CQ of the following form (Figure~\ref{fig:fat-triangle}):
\begin{equation}
    \label{ex:fat-triangle}
    Q(a,b,c) \cd R(x,y) \wedge S(y,z) \wedge T(x,z) \wedge U(a,x) \wedge V(b,y) \wedge W(c,z)
\end{equation}
let $(\Delta, \bm N)$ be the
cardinality constraints stating that every input relation has size at most $N$, and $\rho := \log_N \OUT$. Then,
\begin{align}
  \issubw(Q, \Delta, \bm N, \{\bm F\}) & \leq \max\left\{\frac{3}{2} + \frac{\rho}{3}, 1 + \frac{2\rho}{3}\right\}.
  \label{eqn:fat-triangle:issubw}
\end{align}
\label{prop:fat-triangle}
\end{prop}

\begin{proof}
Let $L := \max\left\{\frac{3}{2} + \frac{\rho}{3}, 1 + \frac{2\rho}{3}\right\}$. We bound the
width using~\eqref{eqn:primal:issubw}. Fix $\calA \subseteq \calT$ and a polymatroid $h
\models (\Delta, \bm N) \wedge \SC_\calA$. It is sufficient to find a tree decomposition in
$\td[\bm F] \cup (\calT \setminus \calA)$ in which every bag $\bm B$ satisfies $h(\bm B)
\leq L$.

Below, $(i,j,k)$ denotes a permutation of $(a,b,c)$, and $(u,v,w)$ denotes the same
permutation of $(x,y,z)$, so that $iu$, $jv$, and $kw$ are the variables of three input
atoms. We consider the following four tree decompositions, each given by its bags:
\begin{align*}
  T_1 &: uvw,\; iu,\; jv,\; kw, &
  T_2 &: iuvw,\; jv,\; kw, &
  T_3 &: iuvw,\; ijvw,\; kw, &
  T_4 &: iuvw,\; ijvw,\; ijkw.
\end{align*}
It is straightforward to verify that $T_4 \in \td[\bm F]$, while $T_1$, $T_2$, and $T_3$ are
not $\bm F$-connex, and thus they belong to $\calT$. All the separator constraints below are
associated with the marginal constraint $(\bm F, \OUT)$. We also use the fact that
\begin{align}
  h(uvw) &\leq \frac{1}{2}\bigl(h(uv) + h(vw) + h(uw)\bigr) \leq \frac{3}{2}.
  \label{eq:fat-triangle:uvw}
\end{align}

\paragraph*{Case 1.}
Suppose that $h(a)$, $h(b)$, and $h(c)$ are all at most $\rho/3$. Then, we pick $T_4$, for
any permutation $(i,j,k)$, because
\begin{align*}
  h(iuvw) &\leq h(uvw) + h(i) \leq \frac{3}{2} + \frac{\rho}{3}, \\
  h(ijvw) &\leq h(vw) + h(i) + h(j) \leq 1 + \frac{2\rho}{3}, \\
  h(ijkw) &\leq h(kw) + h(i) + h(j) \leq 1 + \frac{2\rho}{3}.
\end{align*}

\paragraph*{Case 2.}
Suppose that $h(k) > \rho/3$ for some $k \in \{a,b,c\}$. We consider $T_1$, $T_2$, and
$T_3$ in this order. For each of them, we show that its bags $\bm B$ all satisfy $h(\bm B)
\leq L$. Hence, if it is not in $\calA$, then we pick it; otherwise, $h$ satisfies the
separator constraint that it guards, which we use in the next step.

First, the bags of $T_1$ satisfy $h(\bm B) \leq 3/2$ by~\eqref{eq:fat-triangle:uvw}. If
$T_1 \in \calA$, then with the separator set $\bm C = \{u,v,w,k\}$, it guards the constraint
\begin{align*}
  h(k) + h(i \mid u) + h(j \mid v) &\leq \rho.
\end{align*}
Since $h(k) > \rho/3$, this implies $h(i \mid u) + h(j \mid v) < 2\rho/3$. We name the two
remaining output variables so that $h(i \mid u) < \rho/3$. Then,
\begin{align}
  h(iuvw) &\leq h(uvw) + h(i \mid u) < \frac{3}{2} + \frac{\rho}{3}.
  \label{eq:fat-triangle:bag1}
\end{align}

Second, the bags of $T_2$ satisfy $h(\bm B) \leq L$ by~\eqref{eq:fat-triangle:bag1}. If
$T_2 \in \calA$, then with the separator set $\bm C = \{v,w,k\}$, it guards the constraint
\begin{align*}
  h(k) + h(i \mid vw) + h(j \mid v) &\leq \rho,
\end{align*}
and thus
\begin{align}
  h(ijvw) &\leq h(vw) + h(i \mid vw) + h(j \mid v) < 1 + \frac{2\rho}{3}.
  \label{eq:fat-triangle:bag2}
\end{align}

Third, the bags of $T_3$ satisfy $h(\bm B) \leq L$ by~\eqref{eq:fat-triangle:bag1}
and~\eqref{eq:fat-triangle:bag2}. If $T_3 \in \calA$, then with the separator set $\bm C =
\{k,w\}$, it guards the constraint
\begin{align*}
  h(k) + h(ij \mid w) &\leq \rho.
\end{align*}
To see that $T_3$ is $(\bm F \cup \bm C)$-connex, insert the bag $ijkw$ between the bags
$ijvw$ and $kw$. Hence,
\begin{align}
  h(ijkw) &\leq h(kw) + h(ij \mid w) < 1 + \frac{2\rho}{3}.
  \label{eq:fat-triangle:bag3}
\end{align}

Finally, if $T_1$, $T_2$, and $T_3$ are all in $\calA$, then we pick $T_4$, whose bags
satisfy $h(\bm B) \leq L$ by~\eqref{eq:fat-triangle:bag1},~\eqref{eq:fat-triangle:bag2},
and~\eqref{eq:fat-triangle:bag3}.
\end{proof}

\section{Related Work}\label{sec:related}

\subsection{The PANDA framework}

The past 15 years have witnessed a new paradigm for optimizing and evaluating conjunctive
queries, built on two key ideas. First, one can derive a non-trivial worst-case bound on the
output size of a CQ, or more generally of a disjunctive datalog rule, from commonly
collected input statistics~\cite{MR859293, MR2104047, DBLP:journals/jacm/GottlobLVV12,
DBLP:conf/pods/KhamisNS16, DBLP:journals/siamcomp/AtseriasGM13, DBLP:conf/pods/Khamis0S17}.
Second, one can turn a {\em proof} of this bound into a query plan that answers the query
within the bound~\cite{DBLP:journals/sigmod/NgoRR13, DBLP:conf/pods/NgoPRR12,
DBLP:conf/icdt/Veldhuizen14, theoretics:13722}. The resulting plans are very different from
the traditional plans based on select-project-join trees~\cite{DBLP:conf/lics/Suciu23,
10.1145/3196959.3196990, theoretics:13722}.

These plans boil down to three basic operations: {\em partitioning} the data based on the
frequencies of the values in some columns, {\em joining} relations, and {\em projection}.
Early instances can be traced back to the problem of finding a small pattern in a large
graph. Itai and Rodeh~\cite{DBLP:conf/stoc/Itai77} described an $O(|E|^{3/2})$-time triangle
detection algorithm that partitions the vertices into heavy and light ones at the degree
threshold $|E|^{1/2}$. Alon, Yuster, and Zwick~\cite{DBLP:journals/algorithmica/AlonYZ97}
generalized the idea to $k$-cycle detection, by adjusting the threshold and distributing the
computational load among different tree decompositions of the cycle. More recently,
Bringmann and Gorbachev~\cite{DBLP:conf/stoc/BringmannG25} discovered algorithms for much
more complex patterns.

Marx~\cite{DBLP:journals/jacm/Marx13} was the first to deal with Boolean CQs over relations
of arbitrary arities, using multiple tree decompositions to load-balance. His algorithm
runs in time $\tilde O(N^{c \cdot \subw(Q)})$ on any database of size $N$, where $\subw(Q)$
is the {\em submodular width} of $Q$ and $c > 1$ is a constant. The submodular width is the
optimal parameter for the fixed-parameter tractability of
CSP~\cite{DBLP:journals/jacm/Marx13}, and for a class of subgraph identification and listing
problems in the fine-grained complexity setting~\cite{DBLP:conf/stoc/BringmannG25}.

$\mathsf{PANDA}$~\cite{DBLP:conf/pods/Khamis0S17, theoretics:13722} extends this line of
work to arbitrary CQs, with free variables, under arbitrary input degree constraints. Its
building block is the disjunctive datalog rule (DDR): $\mathsf{PANDA}$ answers a DDR within
its worst-case output size bound, up to a polylogarithmic factor, by following a proof
sequence of the Shannon inequality that proves the bound. Consequently, a CQ $Q$ can be
answered in time $O(N^{\subw(Q)} \cdot \mathrm{polylog}(N) + |Q|)$. The polylogarithmic
factor comes from partitioning a relation into $\log N$ parts at each step.
$\mathsf{PANDAExpress}$~\cite{DBLP:journals/pacmmod/KhamisNS26} removes it: by maintaining
sub-probability measures and partitioning along hyperplanes that are not necessarily
axis-parallel, it answers a DDR in time $O((N+B) \log N)$, where $B$ is the size bound of
the DDR, and thus a CQ in time $O(N^{\subw(Q)} \log N + |Q|)$. The framework has also been
extended to $\ell_p$-norm constraints~\cite{DBLP:journals/pacmmod/KhamisNOS24} and to fast
matrix multiplication~\cite{DBLP:journals/pacmmod/KhamisHS25}.

All of these results are stated in terms of the worst-case input that satisfies the given
statistics. In particular, none of them can exploit the output size, or any other property
of the instance that is not guarded by an input relation. This is the gap that our work
fills, using $\mathsf{PANDAExpress}$ as its main subroutine.

\subsection{Output-Sensitive Algorithms}\label{sec:related:output:sensitive}

Worst-case bounds expressed solely in terms of the input size $N$ can be pessimistic on
instances with small outputs. Output-sensitive bounds also account for the output size
$\OUT$. This distinction is especially important for queries with projection, that could
significantly reduce the output size.

One of the most celebrated result is the classic Yannakakis algorithm
\cite{DBLP:conf/vldb/Yannakakis81} proposed for {\em acyclic CQs} in 1981. The Yannakakis
algorithm takes $O(N + \OUT)$ time if the acyclic CQ is {\em free-connex}, which is already
instance-optimal. For acyclic CQs that are not free-connex, however, the classical analysis
gives only an $O(N \cdot \OUT)$ bound. Amossen and Pagh~\cite{DBLP:conf/icdt/AmossenP09}
tighten this bound to $O(N \cdot \OUT^{1-\frac{1}{k}})$ for star queries with $k$ relations,
with sparse matrix multiplication corresponding to $k=2$. More than four decades after
Yannakakis's seminal result, \cite{DBLP:journals/pacmmod/Hu25,
DBLP:journals/pacmmod/DeepZFK24} improved the output-sensitive results beyond star queries.
In particular, \cite{DBLP:journals/pacmmod/Hu25} proposed an algorithm for arbitrary acyclic CQs running in
$\Theta\left(N \cdot \OUT^{1-\frac{1}{\fnfhtw(Q)}} + \OUT\right)$ time,
where $\fnfhtw(Q)$ is the free-connex fractional hypertree width of $Q$.    This
characterization recovers the optimal bound for free-connex CQs, where $\fnfhtw=1$, as well
as for star queries with $k$ relations, where $\fnfhtw=k$, while determining the minimum
exponent for all remaining acyclic CQs.

For cyclic CQs, a standard approach is to convert the query into an acyclic one using tree
decompositions and then apply an algorithm for acyclic CQs. For example, applying the
algorithm of Hu~\cite{DBLP:journals/pacmmod/Hu25} to one tree decomposition of $Q$ gives a
running time of $O\left(N^{\fhtw(Q)} \cdot \OUT^{1-\frac{1}{\fnfhtw(Q')}} + \OUT\right)$,
where $\fhtw(Q)$ is the fractional hypertree width of $Q$, and $Q'$ is the induced acyclic
query.  Following the PANDA framework, one can use multiple tree decompositions of $Q$ to
obtain a running time of $O\left(N^{\subw(Q)} \cdot \OUT^{1-\frac{1}{\max_{Q'}\fnfhtw(Q')}}
+ \OUT\right)$, where the maximum ranges over the acyclic queries $Q'$ induced by these
decompositions. Restricting the tree decompositions to be free-connex gives a running time
of $O\left(N^{\#\fnsubw(Q)} + \OUT\right)$, where $\#\fnsubw(Q)$ is the \#free-connex
submodular width of $Q$. The relative ordering between these bounds heavily depends on $Q$
and $\OUT$. Our new algorithms show that these bounds are suboptimal in general.

Output-sensitive algorithms can combine combinatorial techniques with FMM by partitioning
the input into sparse and dense parts, which process the sparse part with a combinatorial
output-sensitive algorithm and the dense part with FMM. FMM underlies many algorithms for
detecting and listing subgraph patterns (a special class of CQs with
self-joins)~\cite{DBLP:journals/algorithmica/AlonYZ97,DBLP:conf/stoc/DalirrooyfardMW24,
DBLP:conf/focs/WilliamsW10,DBLP:conf/icalp/BjorklundPWZ14}. FMM has likewise led to faster
output-sensitive algorithms for CQ evaluation~\cite{DBLP:conf/icdt/AmossenP09,
DBLP:conf/soda/AbboudBFK24,
DBLP:conf/sigmod/DeepHK20,DBLP:journals/pacmmod/Hu24,DBLP:journals/corr/abs-2606-02183}. In
this work, we won't purse this dimension for CQ evaluation.

\subsection{Other related work}

There are other lines of work that model the complexity of evaluating a query with
parameters tied to the input instance. Minesweeper~\cite{DBLP:conf/pods/NgoNRR14} and
Tetris~\cite{DBLP:journals/tods/KhamisNRR16} formalized the notion of {\em instance
optimality} using a construct in the spirit of proof complexity. The algorithm is allowed a
certain class of operations, namely comparisons between input values in Minesweeper and
resolutions between geometric boxes in Tetris, and it is instance-optimal if it performs
(roughly) the least number of such operations needed to certify that the output is correct.

In the algorithms community, there is a line of work on listing all the copies of a small
pattern in a graph with $n$ vertices and $m$ edges, in time that depends on the number $t$
of copies, i.e., on the output size. For triangles, Bj\"orklund et
al.~\cite{DBLP:conf/icalp/BjorklundPWZ14} gave output-sensitive listing algorithms for dense
and sparse graphs. For $4$-cycles, there are algorithms running in time $\tilde O(\min(n^2,
m^{4/3}) + t)$~\cite{DBLP:conf/fsttcs/AbboudKLS23,DBLP:conf/stoc/JinX23}. Interestingly, Abboud et
al.~\cite{DBLP:conf/fsttcs/AbboudKLS23} observed that this bound does not extend to the
problem of reporting all pairs of nodes that participate in a $4$-cycle, which is closely
related to our query $Q_3$ from~\eqref{eq:q:cycle:ac}. For $6$-cycles, there is an
algorithm running in time $\tilde O(n^2 + t)$~\cite{DBLP:conf/sosa/JinWZ24}. For
$2k$-cycles in general, the $\tilde O(m^{2-1/k} + t)$ bound of Alon et
al.~\cite{DBLP:journals/algorithmica/AlonYZ97} was recently improved to $\tilde
O(m^{(2k^2-k+1)/(k^2+1)} + t)$, for every $k \geq
3$~\cite{DBLP:journals/pacmmod/NakosNP26}. Beyond cycles, output-sensitive
listing algorithms are known for $k$-cliques, in time that depends on the numbers of smaller
cliques and of $k$-cliques~\cite{DBLP:conf/stoc/DalirrooyfardMW24}, and for more general
patterns~\cite{DBLP:conf/stoc/BringmannG25}. These results are obtained pattern by pattern,
for queries over a single binary relation, and the output size is the only parameter of
the instance that they use beyond $n$ and $m$.

\section{Conclusion}\label{sec:conclusions}

We introduced a framework for answering conjunctive queries that adapts to the input
instance well beyond its output size. The framework rests on three concepts. {\em Separator
constraints} turn marginal constraints, which are cardinality bounds that no input relation
guards, into constraints that a query plan can exploit. {\em Monotonic-head rules}
generalize disjunctive datalog rules, and a $\tornado$ query plan is a program of such
rules, which materializes intermediate tree decompositions in order to guard the separator
constraints. The cost of a $\tornado$ query plan is the {\em instance-sensitive submodular
width}. This width is never larger than the submodular width, it recovers the
output-sensitive bounds for acyclic queries, and the runtime it predicts is achieved by
using $\mathsf{PANDAExpress}$ as a black-box logical join operator. The marginal statistics
do not have to be given in advance: the algorithm estimates them on the fly.

We view this work as a step towards query evaluation and optimization that is highly
adaptive to the instance. Stronger notions of instance optimality have been studied, notably
the certificate-based notions behind
Minesweeper~\cite{DBLP:conf/pods/NgoNRR14} and Tetris~\cite{DBLP:journals/tods/KhamisNRR16},
where the runtime is measured against the size of the smallest proof that the output is
correct. These notions may be too difficult to attain for general queries, because they are
closely related to proof complexity. $\tornado$ query plans offer a compromise: they capture
the properties of the instance through a small set of statistics, while retaining the
generality and the information-theoretic analysis of the $\mathsf{PANDA}$ framework, with
$\mathsf{PANDAExpress}$ as the building block.

There are two natural directions for future work. The first is to learn more about the
instance. Marginal constraints are only one kind of statistics; it would be interesting to
identify other properties of the instance that can be collected during query evaluation and
turned into constraints on the entropy function. The second is to explore query plans beyond
the $\tornado$ architecture. A $\tornado$ query plan is one particular way of organizing
monotonic-head rules into a program, and we do not know whether other programs lead to
smaller widths.

\bibliographystyle{siam}
\bibliography{bib.bib}

\end{document}